\RequirePackage{xcolor}
\documentclass[journal,twoside,web]{ieeecolor}

\usepackage{generic}
\usepackage{cite}
\usepackage{amsmath,amssymb,amsfonts}
\usepackage{algorithmic}
\usepackage{graphicx}
\usepackage{textcomp}
\usepackage[inkscapelatex=false]{svg}

\begin{document}
\title{Beyond the Tool Tip: Arm and Grasp Kinematics Distinguish Surgical Teleoperation Experts\\ from Novices}

\author{Mary Kate Gale$^{1}$, Shujiro Shobayashi$^{1,2}$, Sangeet Satpathy$^{1}$,
Nitsan Davidor$^{3}$, \\ Ilana Nisky$^{3,4}$, Allison M. Okamura$^{1}$%
\thanks{This work was supported in part by the National Science Foundation Graduate Research Fellowship, the Link Foundation Modeling, Simulation, and Training Fellowship, the National Science Foundation under Grant 1828993, the Israeli Science Foundation under grant 327/20, and the U.S.-Israel Binational Science Foundation under Grant 2023022.}
\thanks{$^{1}$Department of Mechanical Engineering, Stanford University, Stanford, CA, USA. {\tt\small mgale7@stanford.edu}}%
\thanks{$^{2}$Robotics Program, \'Ecole Polytechnique F\'ed\'erale de Lausanne, Lausanne, Vaud, Switzerland.}%
\thanks{$^{3}$Department of Biomedical Engineering, Ben-Gurion University of the Negev, Beer Sheva, Israel.}%
\thanks{$^{4}$School of Brain Sciences, Ben-Gurion University of the Negev, Beer Sheva, Israel.}}

\maketitle

\bstctlcite{BSTcontrol}
\begin{abstract}
Unlike most intensely physical pursuits, surgical robotic teleoperation training focuses primarily on task outcomes rather than surgeon biomechanics during task completion. Toward the question of the role of biomechanics in surgical expertise, we sought to characterize the articular motion of expert teleoperators as compared to novice users. Twenty-seven novices and nine experts completed a non-medical cylinder-on-peg transfer task with the da Vinci Research Kit while their upper limb biomechanics were recorded via motion trackers. Expert users completed inversion motions faster than novices and made fewer mistakes, yet traditional measures of skill, like tool-tip path length and movement smoothness, did not distinguish the groups. Instead, expertise appeared in movement distribution patterns across the arm: experts drove the shoulder with higher peak velocity and acceleration and confined the wrist to a smaller range of motion during inversion movements. Additionally, experts better controlled the instrument jaws, opening them less widely and coordinating their movement with simultaneous tool-tip motion. Over the course of the session, novices became faster at task completion but did not converge towards expert-like biomechanical or instrument strategies. These markers of expertise suggest the importance of attention to user biomechanics in the design of future training paradigms. 
\end{abstract}

\begin{IEEEkeywords}
Surgical robotics, Teleoperation, Biomechanics
\end{IEEEkeywords}

\begin{figure*}[!t]
\centerline{\includegraphics[width=\textwidth]{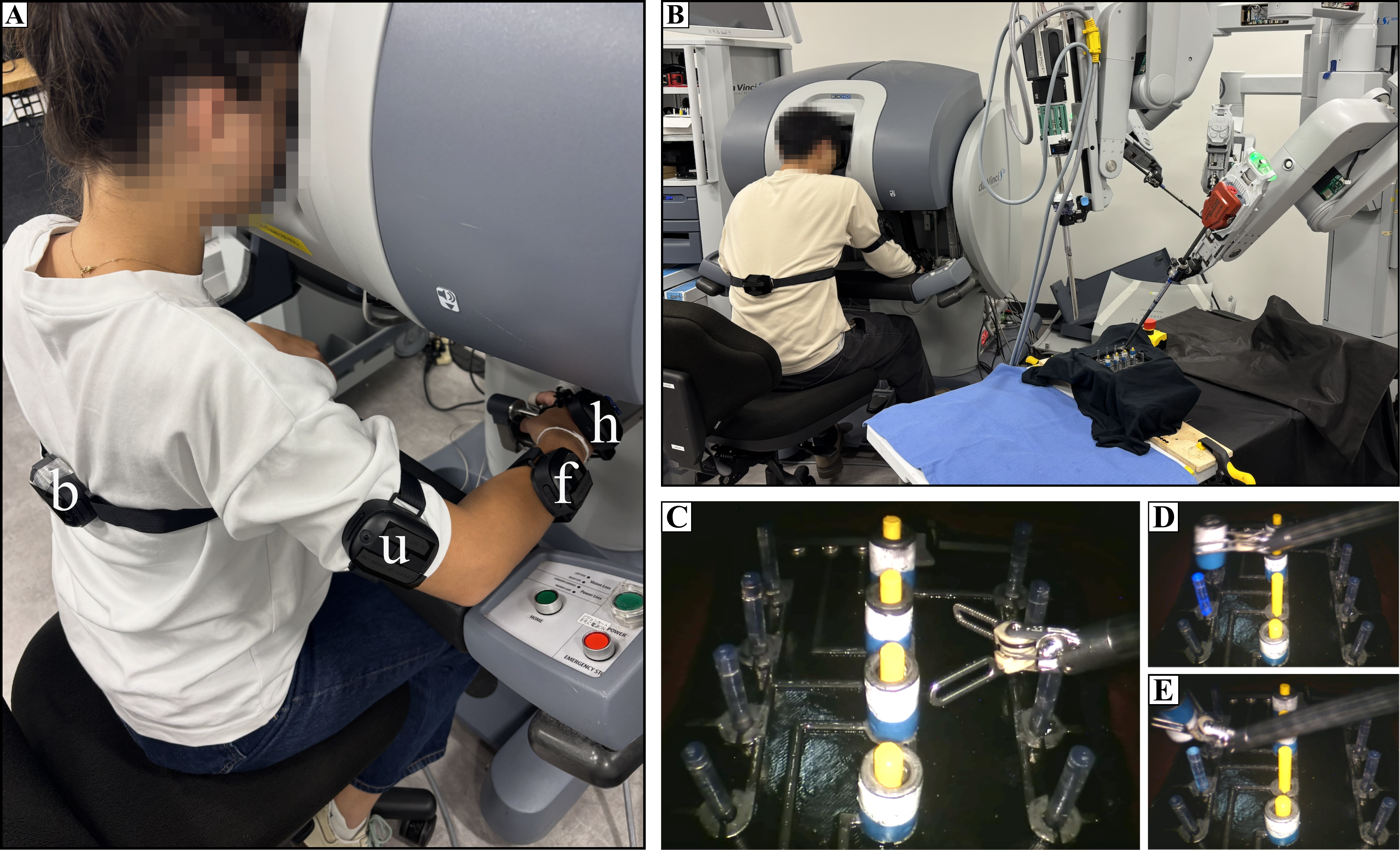}}
\caption{(A) Participant at the dVRK surgeon-side console with motion trackers on the back \textbf{b}, upper arm \textbf{u}, forearm \textbf{f}, and hand \textbf{h}. (B) The da Vinci Research Kit, with the participant at the da Vinci S surgeon-side console at the left and the task board and da Vinci Si patient-side robotic arms on the right. (C) Task board as seen by participants during the study, with cylinders at the home position in the middle column. (D) A non-inversion motion in response to a blue light cue. (E) An inversion trial in response to a white light cue. }
\label{setup}
\end{figure*}

\section{Introduction}
\label{sec:introduction}
\IEEEPARstart{T}{he} number of surgeons who must be trained to proficiency in robot-assisted minimally invasive surgery (RMIS) is growing, as it has become the dominant approach for many surgical procedures \cite{Sheetz2020TrendsProcedures, Bonner2023TrendsBeneficiaries}. However, the rapid proliferation of RMIS has outpaced the development of training, and there is a lack of standardized qualifications nationally and globally for new surgeons \cite{Huffman2021AreProficiency}. Existing curricula, such as the Fundamentals of Robotic Surgery \cite{Satava2020ProvingCurriculumb}, assess proficiency almost exclusively through outcome metrics of the instrument and task: completion time, economy of motion, and errors, with virtual-reality platforms adding tool-tip force and smoothness \cite{Seeliger2024SkillPlatforms, Tausch2012ContentTracker}. These training curricula have been validated as corresponding to successful surgical performance \cite{Gerull2020OperativeCurriculum}, but they treat the surgeon's body as a black box: they measure the output of the operator's arm and ignore the arm itself. By contrast, in other intensely physical pursuits such as sports and music, we understand that biomechanical analysis serves both as a coaching tool and a way to measure expertise \cite{Knudson2007QualitativeCoaching, Furuya2013FlexibilityPerformance}. Surgical teleoperation is just as physical a skill, and omitting teleoperator biomechanics in training and assessment provides an incomplete picture of proficiency. 

A body of work exists on the biomechanics of robotic surgeons during teleoperation, but these studies largely ask and answer questions of ergonomics. In early adoption, RMIS consoles were observed to promote better working ergonomics than traditional laparoscopic or open surgery due to the surgeon's seated, supported posture \cite{vanTHullenaar2017ErgonomicSurgery}. Further work on surgeon ergonomics has demonstrated that, despite improvements in surgeon comfort, robotic surgeons do still experience neck and forearm stiffness, pain, and fatigue \cite{Restaino2026ERGOSurvey, Giberti2014MusculoskeletalAnalysis}. Additionally, robotic surgeons report a different symptom profile, concentrated in the hand, wrist, and fingers, as opposed to the neck and trunk injuries associated with open or laparoscopic surgery \cite{Plerhoples2012TheSurgery, Lee2017DoesSurgery}. Ergonomic research has extended into tracking surgeon movements during teleoperation via wearable IMUs to probe the roots of these ergonomic concerns \cite{Yu2017IntraoperativeQuestionnaires}, demonstrating non-ergonomic neck and trunk angles during live surgery \cite{vanTHullenaar2017ErgonomicSurgery} that can be improved by ergonomic console interventions \cite{Hokenstad2021ErgonomicStudy}. Recent research has indicated that some ergonomic challenges can be overcome with more technical experience, hinting that there is a connection between posture and RMIS expertise \cite{Wong2025ErgonomicReview}. However, this work treats body posture as a risk factor for occupational injury and stops short of assessing how it may contribute to task performance. 

Prior work on skill acquisition in RMIS has positioned early training as a motor adaptation problem: novices must transfer familiar movements to a novel control system, with manipulator dynamics that themselves alter user motion \cite{Nisky2014EffectsSurgeons}. To accelerate this adaptation, a substantial body of surgical training literature has focused on the provision of sensory feedback, including real-time kinesthetic guidance and error amplification \cite{Coad2017TrainingSystem, Oquendo2024HapticEnvironment}, visual and haptic cues for needle driving \cite{Caccianiga2021Multi-sensoryVisuo-haptic}, relocated haptic feedback \cite{Vuong2025EffectsTask}, and vibrotactile and visual performance feedback delivered at different points in the learning process \cite{Gale2026EffectTask}. The presence of these interventions reliably changes trainee performance, but every outcome of these studies is measured at the tool tip: applied force, completion time, orientation error. Such designs treat the operator's arm as a conduit through which the surgical tool is moved, rather than a potential target for guidance and feedback. 

What is currently known about surgeon arm kinematics comes from studies of expert motor control. When comparing movements of experts and novices in a simple planar reaching task with a clinical da Vinci Si, Nisky et al. found that the dynamics of the surgeon-side robotic manipulator alter user movements relative to freehand motion and that experts are differentiable from novices in movement speed, smoothness, and accuracy \cite{Nisky2013KinematicStudy, Nisky2014EffectsSurgeons}. Applying uncontrolled manifold analysis to the same set of movements, they found that experts coordinate their joint angles to stabilize hand movements more than novices, and that the presence of the robotic manipulator increases this endpoint stabilization in experts, while destabilizing hand movements in novices \cite{Nisky2013ASurgery, Nisky2014UncontrolledNovices, Buzzi2019AnTelemanipulation}. These findings demonstrate that expertise is detectable in how the redundant degrees of freedom in the human arm are controlled, not simply how the arm moves the robotic manipulator. These studies were limited to a simple point-to-point reaching motion \cite{Nisky2013ASurgery, Nisky2014UncontrolledNovices} and planar path following \cite{Buzzi2019AnTelemanipulation} to separate motor control strategies from surgical procedural knowledge, and analysis treated the arm and its stability as one unit, rather than decomposing which joints contributed to endpoint stability or instability. How experts recruit upper-limb joints, including the shoulder, elbow, and wrist, during complex motions that require three-dimensional translation and orientation changes (similar to what would be required in a surgical procedure) has not previously been examined.

The arm is redundant in its degrees of freedom, and how that redundancy is resolved changes with skill \cite{Bernstein1967TheMovements}. Early learners often ``freeze" degrees of freedom to simplify control \cite{Guimaraes2020FreezingReview}, and Bernstein proposed that they are later released in a proximal-to-distal order, a pattern consistent with previous expert-novice comparisons in arm coordination \cite{Verrel2014ArticulatedBowing}. Across many disciplines, expertise is marked by task-specific, fine-tuned distal control: expert cellists rely on the wrist and elbow for bow control \cite{Verrel2014ArticulatedBowing}, expert pianists better redistribute motion between distal and proximal joints when tempo and force demands change \cite{Furuya2013FlexibilityPerformance}, and skilled ball-throwers show less distal joint variability at high throwing speeds \cite{Wagner2012MovementTechniques}. This signature of expertise is not limited to ``more" or ``less" movement of distal joints, however; for more demanding movements, proximal joints like the shoulder are used to drive across a larger space, while for smaller, easier movements, distal joints like the wrist can carry much of the motion. Within surgical robotics, these joint distinctions interact with the surgeon-side manipulator itself, which has its own dynamics that novice teleoperators must learn and integrate with their internal motor control strategy.

To test how biomechanical strategies indicate expertise, we conducted a study in which 27 novices and 9 expert teleoperators completed a non-clinical cylinder-on-peg transfer task on a da Vinci Research Kit while upper-limb biomechanics were recorded and resolved into seven joint degrees of freedom. Because expertise affects movement speed and inter-joint coordination during teleoperation \cite{Nisky2014EffectsSurgeons, Nisky2014UncontrolledNovices}, we hypothesized that experts would drive the joints of the arm with higher peak velocity and acceleration than novices. We explored whether this difference was uniform across the arm, or whether it was distributed differently between proximal and distal joints, as it is in other skilled manual tasks \cite{Verrel2014ArticulatedBowing, Furuya2013FlexibilityPerformance}. Furthermore, since previous work has demonstrated that novices can partially adapt to manipulator dynamics within a session \cite{Nisky2014EffectsSurgeons}, we expected novices, but not experts, to adapt their joint-level control strategies over the forty trials.

This work contributes (1) joint-level characterization of expert surgeons' and novices' motor control strategies during a three-dimensional manipulation task, (2) an exploratory comparison of instrument jaw control between the two groups, and (3) within-session learning curves that demonstrate that, if left unprompted, these motor control strategies do not change significantly within a brief experiment. A preliminary analysis of this work, limited to joint range of motion, was presented as a late-breaking abstract at IEEE IROS 2026 \cite{Gale2026FineExpertiseArxiv}. This paper adds further analysis of kinematics and task performance, learning curves, detailed description of the inverse kinematics pipeline, and duration-controlled and equivalence statistics.

\section{Methods}
\subsection{Experimental Setup}

\subsubsection{Hardware}
During the experiment, participants were taught to complete a cylinder-on-peg transfer task. The task board consisted of a 127 mm $\times$ 127 mm PLA base plate with 12 embedded pegs in a  $4\times3$ grid (Figure~\ref{setup}C). The center column of pegs served as home base for 4 rigid cylinders, each of which was white on the top half and blue on the bottom half. The 8 outer pegs were constructed of a clear resin and each had one blue and one white LED embedded underneath that could be selectively illuminated to indicate target cylinder placement -- both location and orientation. The surface of the task board and the top and bottom of each cylinder were electrified with conductive paint, allowing for real-time detection of cylinder placement and removal on each peg. The task board was rigidly mounted on a Mini45 6-degree-of-freedom (DoF) force/torque sensor (ATI Industrial Automation, Apex, NC).

Participants completed the task while teleoperating a da Vinci Research Kit (dVRK), an open-source research-enabled version of Intuitive Surgical's da Vinci Surgical System \cite{Kazanzides2014AnSystem}. The dVRK consisted of a da Vinci S surgeon-side console and vision tower and da Vinci Si patient-side arms (Figure~\ref{setup}B). The scaling factor between surgeon-side arm movement and patient-side arm movement was set to 0.45. 

The patient side arm was instrumented with bipolar fenestrated forceps for participants to complete the transfer task, and they were instructed that they could only use the right-hand surgeon side arm. Additionally, they were not permitted to move the camera arm or clutch to adjust the workspace. The initial positions of the surgeon-side manipulator and patient-side tool and camera arms were manually tuned by experimenters before each participant to ensure that the entire task board was visible and accessible without the need for camera movement or clutching. 

During the experiment, participants wore four 6 DoF IMU- and vision-based motion trackers (HTC, Taoyuan, Taiwan) (Figure~\ref{setup}A). These trackers were affixed to the mid-back, right upper arm, right forearm, and the back of the right hand. The upper arm and forearm trackers were placed on the dorsal side of the arm to prevent camera occlusion by the body of the dVRK console.

\subsubsection{Data acquisition}
Data streams included kinematics of the patient-side robotic arms, video footage of the task, start and stop times for each trial, 3D location and orientation of all four motion trackers, and force and torque applied to the task board. 

The robot kinematics, trial timing, and task video were recorded from the same Linux PC and were synchronized with system timestamps. The motion tracker and force sensor data were recorded from a Windows PC and streamed live as one packet over UDP to the Linux PC during experimentation for synchronization with other data streams.

The robot kinematics included the measured 6-DoF tool-tip Cartesian pose and velocity, measured 6-DoF joint state, and measured jaw state for the patient-side robotic arms and were measured at approximately 200 Hz. The stereoscopic task video was captured from the da Vinci endoscope and recorded at 30 Hz. Timing for each trial (initial light cue, cylinder lift, and cylinder placement) was controlled by an Arduino Due and recorded at 100 Hz resolution.

The motion tracker data included 3D position and quaternion orientation from each of four motion trackers and were streamed at approximately 70 Hz then resampled to 60 Hz. Before the beginning of the experiment and at the end of the inter-block break, participants were asked to hold a T-pose with palms facing the ground for 5 seconds; this known pose allowed for calibration when aligning tracker quaternion output to the anatomical model. The force sensor data included 6-DoF force and torque as applied to the task pad and were also recorded at 60 Hz.

\subsection{Participants}
Forty-four participants were recruited for the study (between 19 and 65 years of age; 22 female, 20 male, and 2 non-binary; 41 right-handed). The experimental protocol was approved by Stanford University’s Institutional Review Board (protocol \#22514), and all participants gave informed consent. Ten of the recruited participants were expert teleoperators, who were robotic surgeons with over 250 hours of laparoscopic teleoperated surgical robotic experience. The remaining 34 participants were novices, with no surgical or medical experience. Of the recruited participants, 8 participants (7 novices and 1 expert) were excluded from statistical analysis. Two participants were excluded due to mechanical problems with the experimental system, five were excluded due to data corruption, and one was excluded due to noncompliance with study instructions. After exclusions, there were 36 total participants, 27 novices and 9 experts. 

\begin{figure}[!t]
\centerline{\includegraphics[width=\columnwidth]{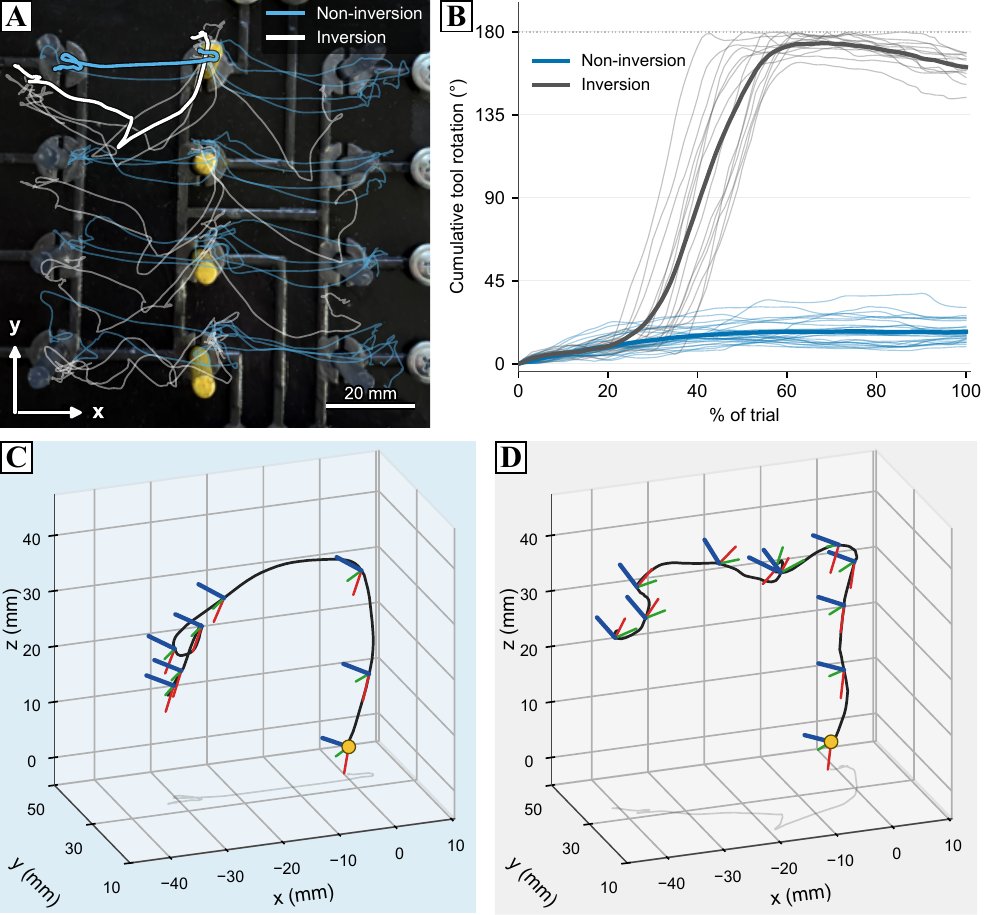}}
\caption{Sample instrument motion for the two trial types taken from one expert participant. (A) Tool-tip paths from the center pegs to the target pegs, viewed from above. The two trials shown in (C) and (D) are drawn in bold. (B) Cumulative tool rotation since lift versus normalized trial time; average in bold. (C) A non-inversion trial and (D) an inversion trial to the same target peg. The instrument-tip frame is marked every 0.5 s: $z$ (instrument axis) is thick blue line, $x$ is red, $y$ is green. The yellow dot marks lift location.}
\label{trajectories}
\end{figure}

\subsection{Procedures}
During the experiment, participants were instructed to complete a pick-and-place task with the cylinders on the task board. At the beginning of each trial, two pegs in the same row lit up with the same color. This indicated the target cylinder to lift, as well as the desired orientation of its placement. The participant then picked up the indicated cylinder; when the cylinder was lifted from the task board, one light turned off and the other remained on to indicate the ``target" location. The participant then placed the cylinder on the target peg with the color of the light facing down (Figure~\ref{setup}D--E). Cylinders always began with the blue half on the bottom, so a blue light meant that the cylinder should be moved across without any change in orientation, and a white light meant that the cylinder needed to be turned upside down before placement. Figure~\ref{trajectories} shows representative tool-tip paths and cumulative tool rotation for both trial types from one expert participant; inversion trials required approximately $180^\circ$ of tool rotation about the instrument axis in addition to transport. 

Novice participants were advised that for the inversion (white light) trials, it was easier to first invert the forceps before grasping the cylinder (as opposed to gripping it straight on and then inverting mid-air); experts were also given this advice but told to use whatever method felt most natural to them. 

All participants were told to complete the task as quickly and smoothly as possible. The experiment consisted of forty trials, broken into two twenty-trial blocks with a three-minute break in between. The order of light location and color per trial was randomized but the same across all participants, with 26 non-inversion and 14 inversion cues presented. During the course of the experiment, if the participant dropped a cylinder or there were mechanical issues within a trial, the trial was manually reset by the experimenter and the participant was instructed to start the trial from the beginning.

\begin{figure}[!t]
\centerline{\includegraphics[width=\columnwidth]{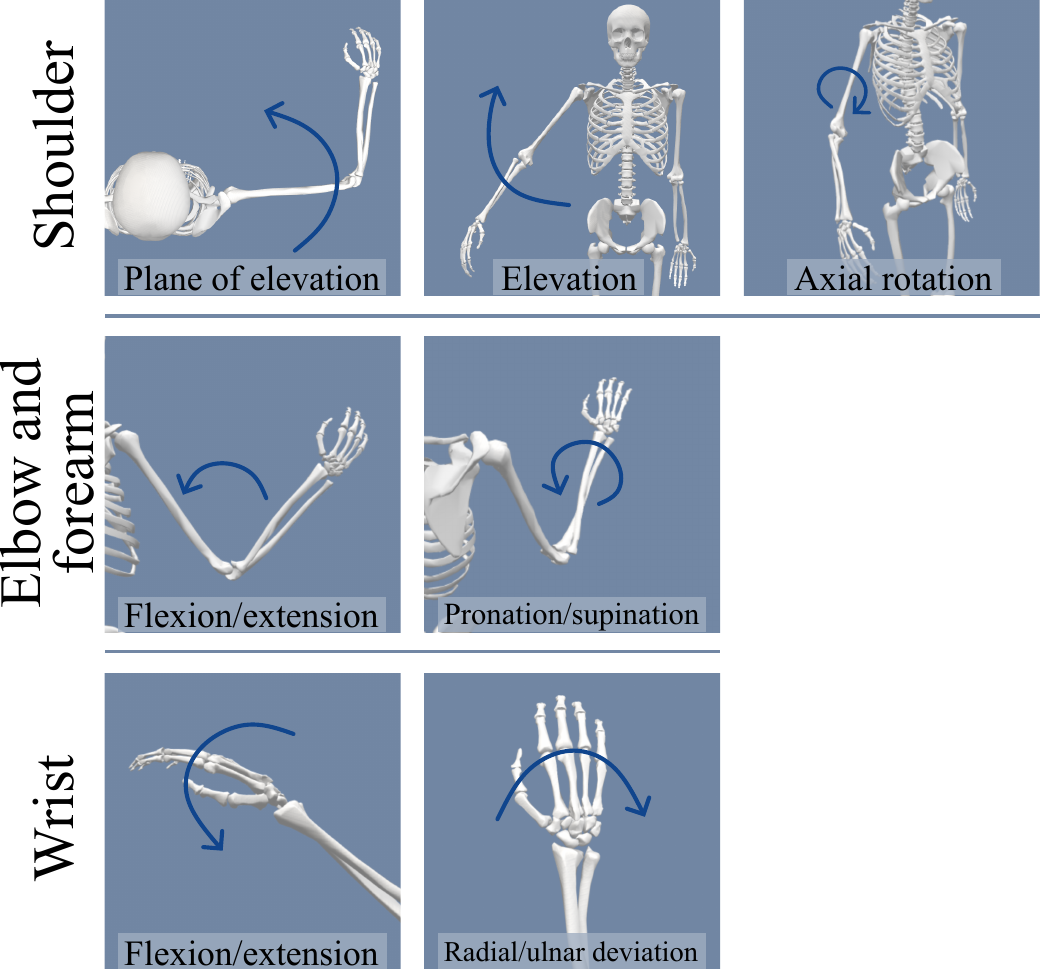}}
\caption{Joint degrees of freedom measured for the shoulder, elbow/forearm, and wrist. Arrow head indicates positive direction of DoF.}
\label{joints}
\end{figure}

\subsection{Joint Angle Computation}
After experimentation, tracker quaternion orientations were exported and converted into upper-limb joint angles using OpenSim and the OpenSense IMU Inverse Kinematics pipeline \cite{Delp2007OpenSim:Movement, AlBorno2022OpenSense:Durations}. Joint movements were modeled based on a modified version of the Lai-Uhlrich full-body model distributed with OpenCap \cite{Lai2017WhyTasks}, \cite{Uhlrich2022MuscleForce}, \cite{Uhlrich2023OpenCap:Videos}, in which the acromial shoulder joint is replaced by a scapulothoracic body and a glenohumeral joint in accordance with International Society of Biomechanics conventions \cite{Wu2005ISBHand}. The model was further modified: the right wrist was converted from a welded joint to a 2-DoF joint allowing for wrist flexion and extension ($-70^\circ$ to $+80^\circ$) and radial-ulnar deviation ($-25^\circ$ to $+35^\circ$) \cite{Gonzalez1997HowMoments}. The forearm pronation-supination range was widened to prevent limits being reached during inversion trials. Pelvis, left arm, right scapulothoracic translation, and lower limb coordinates were all locked; three lumbar coordinates (extension, lateral bending, and axial rotation) were left unlocked to account for movement of the torso sensor. Following ISB conventions \cite{Wu2005ISBHand}, seven right arm DoFs were computed: shoulder plane of elevation, shoulder axial rotation, shoulder elevation, elbow flexion/extension, forearm pronation/supination, wrist flexion/extension, and wrist radial/ulnar deviation (Figure~\ref{joints}).

Before pose computation, raw quaternions were norm-gated ($0.5 \leq \|\mathbf{q}\| \leq 1.5$) to remove invalid data points; this excluded 0.72\% of samples from all sensors. Additionally, glitches consisting of out-and-back spikes of over $12^\circ$ or velocity spikes of more than $2000^\circ /$s were removed, which accounted for less than $0.005\%$ of data. Removed samples were reconstituted by SLERP interpolation at 60 Hz. 

Due to occasional issues in wireless connectivity between the motion trackers and the receiving PC, some trials had lapses in signal from individual trackers. If a tracker was lost for more than 2 seconds within a trial, articular DoFs related to that tracker were excluded from the trial (e.g., a dropout in the hand tracker would lead to exclusion in wrist DoFs but not shoulder DoFs). These dropouts resulted in partial exclusion of 12 trials, or $0.83\%$ of trials. 

For each participant, the model was aligned so that its heading matched the torso tracker. Then, individual sensor-to-segment offsets were calibrated using the most static 2-second window of the known T-pose before each block. Once sensors were placed on the model, the OpenSense IMU Inverse Kinematics solver was used to reconstitute the seven upper limb DoFs at 60 Hz. Reconstruction quality was assessed per sensor and per trial as the RMS error between IMU orientation and model-predicted body segment orientation. Within a trial, body segments that could not be solved under $20^\circ$ of error were flagged and excluded after inspection, which accounted for partial or complete exclusions within 49 trials ($3.4\%$). Additionally, the inverse kinematic solver occasionally stalled and held all body joints still while the trackers continued to move; the 34 trials (2.4\%) where this occurred for a period of $\geq0.5$ seconds that covered more than $5\%$ of total trial time were entirely excluded. Finally, trials in which any joint angle changed by more than $10^\circ$ between consecutive frames ($600^\circ$/s at 60 Hz) were flagged; these jumps arose either from tracker orientation spikes below the de-glitching threshold or from the solver switching between kinematically equivalent arm–trunk configurations. The DoFs of the affected joint were excluded from those 14 trials (1.0\%).

Joint angles were low-pass filtered with a fourth-order zero-lag Butterworth filter (4 Hz) before numerical differentiation to compute velocity and acceleration. The filter cutoff was chosen by residual analysis \cite{Winter2009BiomechanicsMovement}, which gave optimal cutoffs of 3.1--5.8 Hz across the seven DOFs.

\subsection{Metrics}
To ensure that biomechanical analysis was conducted only on the successful movement within each trial, trial timing was manually edited via video review so that each trial contained only a single lift to place movement. Of the 1,440 trials, 276 trials ($19.2\%$) had timing corrections. 199 trials had edits to the lift time: 106 trials were trimmed because the participant dropped the cylinder and had to begin the trial again (median $+15.6$ second correction), 47 trials were edited because the participant grasped the cylinder, let go of it, and re-grasped it (median $+4.8$ second correction), and 46 trials were edited due to mechanical issues, such as the task board being bumped and incorrectly registering a lift (median $+4.4$ second correction). 86 trials had edits to the place time, all because the contact between the cylinder and the task pad was not registered properly at the time of placement (median $-1.8$ second correction). All performance metrics were computed within the corrected lift to place window within each trial, unless otherwise noted. 

Performance metrics were analyzed by trial type (blue light/non-inversion trials vs. white light/inversion trials). Unless otherwise noted, all metrics were computed within each trial and averaged within the two trial types for each participant. Metrics were then averaged across all participants in a group.

\subsubsection{Joint kinematics}
Joint \textbf{range of motion (ROM)} ($^\circ$) was computed as the 5th to 95th percentile span of unfiltered joint angles within a single trial.

Joint \textbf{peak angular velocity} ($^\circ/$s) was the 95th percentile of absolute joint angle velocity within a single trial.

Joint \textbf{peak angular acceleration} ($^\circ/$s$^2$) was the 95th percentile of absolute joint angle acceleration within a single trial.

\textbf{Wrist-to-shoulder ratio, velocity and acceleration} (unitless) was the ratio of wrist movement to shoulder movement within a trial. Within each frame, wrist and shoulder rates (velocity and acceleration) were computed as the root sum square of the relevant DoFs (wrist flexion/extension and radial/ulnar deviation; shoulder plane of elevation, axial rotation, and elevation). The 95th percentile of these rates was taken within a trial and the wrist-to-shoulder ratio was computed as $\omega_{wrist}/\omega_{shoulder}$ for joint angular velocity and $\alpha_{wrist}/\alpha_{shoulder}$ for joint angular acceleration. Because these ratios were bounded below by zero and right-skewed, per-participant values were computed by geometric mean across trials rather than arithmetic mean, and group comparisons were calculated with the mean log-ratio. The 95th percentile shoulder rate was also reported as peak shoulder speed when examining performance changes across the entire study in Section III.D.

\subsubsection{Task performance}
Task \textbf{completion time} (seconds) was computed as the difference between the cylinder lift time and placement time on the target peg. 

Task \textbf{drop rate} was the percentage of trials where a participant dropped the cylinder and needed the trial reset.

\textbf{Tool-tip path length} (mm) was the sum of 3D Euclidean distances between consecutive positions of the forceps during a trial.

Movement \textbf{smoothness} (unitless) was computed as spectral arc length (SPARC) \cite{Balasubramanian2015OnSmoothness} of the tool-tip movement with a 10 Hz cutoff and a 0.05 amplitude threshold.

\textbf{Applied force} (N) was computed from the magnitude of the three-dimensional force applied to the task board, corrected by each trial's baseline (median force during the 1 s before the light cue) to remove slow sensor drift. Mean and peak trial force were computed in the span between lift and placement, and peak placement force was computed within $\pm0.5$ s of cylinder placement. 28 trials in which the force value did not return to baseline after cylinder placement were excluded from force analysis.

\subsubsection{Instrument jaw}
\textbf{Jaw opening on approach} (rad) was computed as the maximum forceps jaw opening during the 3 seconds immediately prior to cylinder lift during a trial, and \textbf{jaw opening at release} (rad) was the maximum forceps jaw opening during the $\pm 1.5$ seconds around cylinder placement.

\textbf{Jaw movement} (rad) was the total absolute jaw angle change from 3 seconds before cylinder lift until 1.5 seconds after cylinder placement.

\textbf{Jaw-tool simultaneity} was the percentage of jaw movement within a trial that occurred while the tool was moving at more than 10 mm/s.

\subsection{Statistical Analysis}
Of all 1,440 trials, 124 trials (8.6\%) were partially or entirely excluded from analysis. Twelve trials were excluded due to tracker dropout, 49 due to tracker glitches, 34 due to IK solver stall, and 14 due to abrupt joint-angle jumps, as described in Section II.D. For these trials, because the data issues were limited to motion trackers, metrics unrelated to upper-limb kinematics (i.e., task performance and instrument jaw metrics) were still computed and included. Additionally, if only some motion trackers were unreliable within a trial, the upper-limb kinematic metrics that were unrelated to affected trackers were still included. Eleven trials were excluded due to task or equipment issues such as robot malfunction or peg breakage, and 4 were excluded due to incorrect cylinder orientation at placement. For these trials with behavioral and mechanical errors, no metrics were computed.

To determine the effects of experience level on joint movement and task performance, non-parametric statistical tests were used due to underlying lack of normality. A two-sided Mann--Whitney U test with effect size $r = \lvert Z\rvert/\sqrt{N}$ ($N=36)$ was used to determine the difference in metrics between experts and novices separately for each trial type. For visualization of effect size, each joint kinematic comparison was expressed as the percent difference between expert and novice group means. Benjamini--Hochberg false discovery rate \cite{Benjamini1995ControllingTesting} was controlled within each joint (three shoulder DoFs, two elbow/forearm DoFs, and two wrist DoFs) for each joint kinematic metric and trial type. Correction families were defined by joint because DoFs within a joint are mechanically coupled and derived from the same sensor pair; all other comparisons were uncorrected. All 95\% confidence intervals displayed in the figures are percentile bootstrap intervals: participants were resampled with replacement within each group 10,000 times, the plotted statistic was recomputed on each resample, and the 2.5th and 97.5th percentiles of the resulting distribution were taken as the interval.

To determine metric change within a participant during the course of the study, a Wilcoxon signed-rank test was used to compare the average of that metric during the first five and last five trials of each trial type within the experiment. 

Because experts completed trials faster, metrics considered as potential speed-independent strategy markers (jaw-tool simultaneity and wrist-to-shoulder ratio) were additionally tested with a partial Spearman correlation between group and metric, controlling for mean trial duration (permutation p, 20,000 permutations). For tool-tip path length and movement smoothness, equivalence was assessed with two one-sided Welch tests (TOST) at $\alpha = 0.05$, which corresponds to the 90\% confidence interval of the difference between groups lying within $\pm15\%$ of the novice group mean, a margin smaller than the 25--40\% expert--novice differences in path length and economy of motion reported by validated robotic skill assessments \cite{Tausch2012ContentTracker, Kenney2009FaceSurgery}.

Results are reported as (as relevant): group mean $\pm$ SEM, Mann--Whitney or Wilcoxon signed-rank \textit{p}, Benjamini--Hochberg \textit{q} (joint kinematic comparisons only), effect size \textit{r}, 90\% CI of the difference between groups as a percentage of the novice mean, TOST \textit{p}, and partial Spearman $\rho_{\text{partial}}$ with permutation \textit{p}. Significance was determined at $\alpha=0.05$, applied to \textit{q} for joint kinematic comparisons and \textit{p} otherwise.

\begin{figure}[!t]
\centerline{\includegraphics[width=\columnwidth]{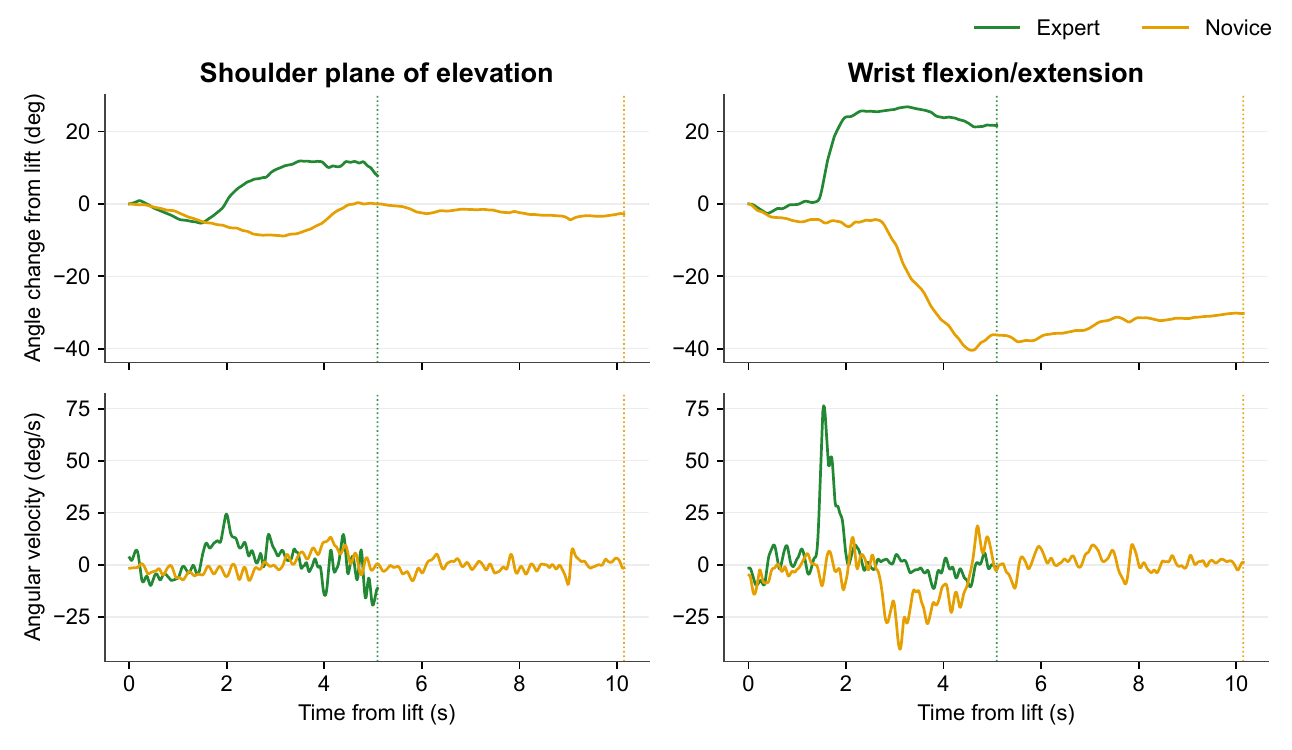}}
\caption{Kinematic metrics for shoulder plane of elevation (left) and wrist flexion/extension (right) for a sample expert and novice participant during the same inversion trial. Dotted vertical line represents cylinder placement time for expert (5.1s) and novice (10.2s).}
\label{example_trial}
\end{figure}

\begin{figure*}[!t]
\centerline{\includegraphics[width=\textwidth]{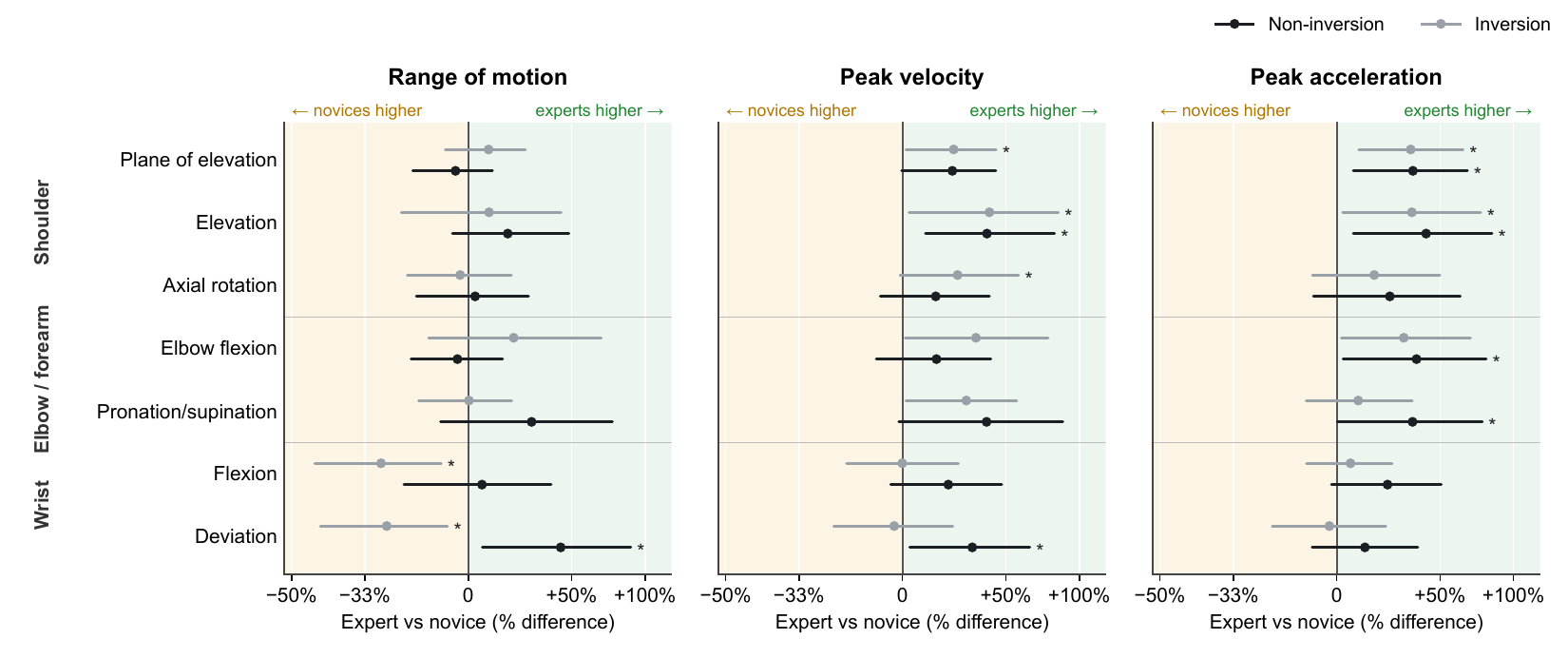}}
\caption{Differences between experts and novices in upper-limb kinematics during non-inversion (black) and inversion (gray) trials. Points show the percent difference between expert and novice group means (positive: experts higher; negative: novices higher). Horizontal lines are bootstrapped 95\% confidence intervals. Stars represent significant differences ($q < 0.05$) from Mann--Whitney U tests with Benjamini--Hochberg correction within each joint.}

\label{kinematics}
\end{figure*}

\begin{figure}[!t]
\centerline{\includegraphics[width=\columnwidth]{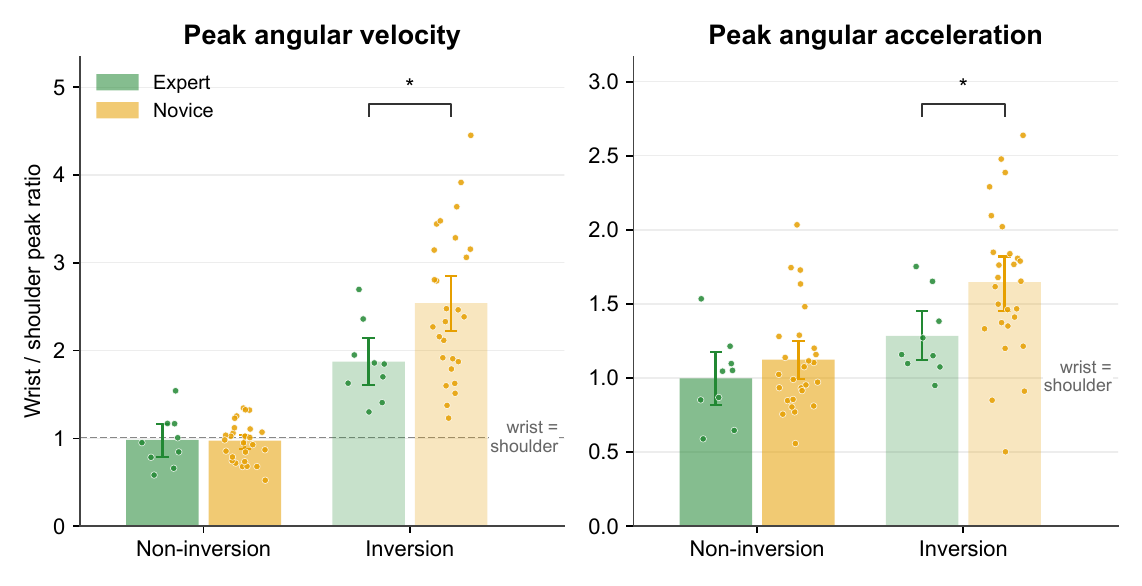}}
\caption{Ratio of wrist-to-shoulder peak angular velocity (left) and acceleration (right) for experts and novices during non-inversion (darker bars) and inversion (lighter bars) trials. Starred pairs represent statistically significant differences between groups. Error bars represent the 95\% confidence interval.}
\label{wrist_shoulder}
\end{figure}

\section{Results}
\subsection{Upper-Limb Kinematics}
In upper-limb biomechanics, experts distinguished themselves from novices by driving the shoulder with higher peak velocity and acceleration in both trial types, and, during the more demanding inversion trials, by confining the wrist to a smaller range of motion. Figure~\ref{example_trial} displays a sample inversion trial for an expert and novice participant, demonstrating the expert's higher velocity in the shoulder and lower angular ROM in the wrist for the same movement.

To examine the biomechanical signature of expertise, range of motion, peak angular velocity, and peak angular acceleration were computed within each trial type and compared between experience levels (Figure~\ref{kinematics}).

\subsubsection{Range of motion}
In inversion trials, experts used a smaller range of motion than novices in both wrist flexion/extension (experts $33.2^\circ\pm4.1^\circ$; novices $46.7^\circ\pm2.6^\circ$; $q = 0.025$, $r = 0.37$) and wrist radial/ulnar deviation (experts $24.8^\circ\pm3.0^\circ$; novices $34.2^\circ\pm2.0^\circ$; $q = 0.025$, $r = 0.41$). Additionally, in non-inversion trials, experts used a larger range of motion than novices in wrist radial/ulnar deviation (experts $8.4^\circ\pm1.1^\circ$; novices $5.8^\circ\pm0.4^\circ$; $q = 0.049$, $r = 0.37$). There were no other significant differences in joint ROM between experts and novices.

\subsubsection{Peak velocity}
In inversion trials, experts had a significantly higher peak velocity in shoulder plane of elevation (experts $15.7\pm1.2^\circ/\text{s}$; novices $12.9\pm0.8^\circ/\text{s}$; $q = 0.046$, $r = 0.37$), shoulder elevation (experts $14.2\pm2.0^\circ/\text{s}$; novices $10.1\pm0.7^\circ/\text{s}$; $q = 0.046$, $r = 0.33$), and shoulder axial rotation (experts $16.4\pm1.6^\circ/\text{s}$; novices $13.2\pm1.0^\circ/\text{s}$; $q = 0.046$, $r = 0.34$).  

In non-inversion trials, experts had a significantly higher peak velocity in shoulder elevation (experts $7.5\pm1.0^\circ/\text{s}$; novices $5.4\pm0.3^\circ/\text{s}$; $q = 0.016$, $r = 0.47$) and wrist radial/ulnar deviation (experts $11.6\pm1.2^\circ/\text{s}$; novices $8.9\pm0.7^\circ/\text{s}$; $q = 0.045$, $r = 0.38$). There were no other significant differences in joint peak velocity between experts and novices.

\subsubsection{Peak acceleration}
In inversion trials, experts had a significantly higher peak acceleration in shoulder plane of elevation (experts $171\pm11^\circ/\text{s}^2$; novices $128\pm11^\circ/\text{s}^2$; $q = 0.027$, $r = 0.44$) and elevation (experts $123\pm16^\circ/\text{s}^2$; novices $92\pm6^\circ/\text{s}^2$; $q = 0.041$, $r = 0.37$).

In non-inversion trials, experts had a significantly higher peak acceleration in shoulder plane of elevation (experts $137\pm13^\circ/\text{s}^2$; novices $101\pm8^\circ/\text{s}^2$; $q = 0.028$, $r = 0.39$) and elevation (experts $86\pm11^\circ/\text{s}^2$; novices $60\pm4^\circ/\text{s}^2$; $q = 0.022$, $r = 0.45$), elbow flexion/extension (experts $161\pm21^\circ/\text{s}^2$; novices $118\pm9^\circ/\text{s}^2$; $q = 0.039$, $r = 0.35$), and forearm pronation/supination (experts $215\pm31^\circ/\text{s}^2$; novices $160\pm9^\circ/\text{s}^2$; $q = 0.039$, $r = 0.34$). There were no other significant differences in joint peak angular acceleration between experts and novices.

\subsubsection{Wrist-to-shoulder ratio}
Because peak joint velocities scale with overall movement speed, and experts completed trials faster, the ratio of wrist-to-shoulder peak velocity and acceleration was computed within each trial (Figure~\ref{wrist_shoulder}); this ratio controls for overall movement speed and instead describes how movement was distributed between the proximal and distal arm.

In inversion trials, experts had a lower wrist-to-shoulder ratio than novices for both peak velocity ($1.86 \pm 0.15$ vs.\ $2.53 \pm 0.16$; $p = 0.033$, $r = 0.36$) and peak acceleration ($1.28 \pm 0.09$ vs.\ $1.64 \pm 0.10$; $p = 0.017$, $r = 0.40$), and both differences remained after controlling for trial duration (velocity: $\rho_{\text{partial}} = -0.42$, $p = 0.012$; acceleration: $\rho_{\text{partial}} = -0.46$, $p = 0.005$). Ratios did not differ between groups in non-inversion trials.

\begin{figure}[!t]
\centerline{\includegraphics[width=\columnwidth]{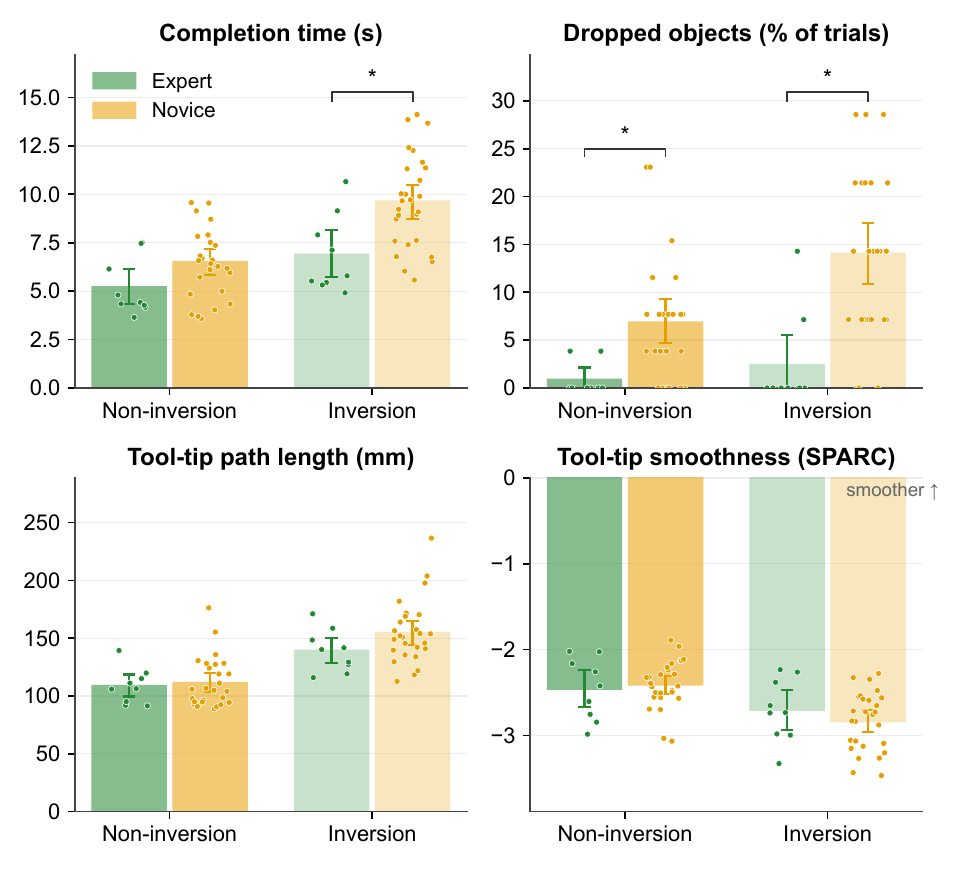}}
\caption{Task performance metrics for experts and novices during non-inversion (darker bars) and inversion (lighter bars) trials. Starred pairs represent statistically significant differences between groups (Mann-Whitney U). Error bars represent the 95\% confidence interval.}
\label{performance}
\end{figure}
\subsection{Task Performance}
In task performance, experts primarily distinguished themselves from novices in the time taken to complete inversion trials and the presence and number of errors made during task completion (Figure~\ref{performance}). Experts completed inversion trials more quickly than novices (experts $6.9\text{s}\pm0.7\text{s}$; novices $9.6\text{s}\pm0.5\text{s}$; $p = 0.005$, $r = 0.47$); there were no significant differences in non-inversion trial completion time between groups (experts $5.2\text{s}\pm0.5\text{s}$; novices $6.5\text{s}\pm0.3\text{s}$; $p = 0.071$, $r = 0.30$).

Experts dropped the cylinder significantly less than novices in both non-inversion (experts $0.9\%\pm0.6\%\text{ of trials}$; novices $6.8\%\pm1.2\%\text{ of trials}$; $p=0.002$, $r=0.52$) and inversion (experts $2.4\%\pm1.7\%\text{ of trials}$; novices $14.0\%\pm1.6\%\text{ of trials}$; $p<0.001$, $r=0.57$) trials. Six out of nine experts did not have any drop errors at all, whereas only one of 27 novices never dropped the cylinder. Of the three experts that did have drop errors, the median number of total drops was 1, as opposed to a median of 4 drops for novices. 

Experts and novices did not display any significantly differentiable behavior in tool-tip path length or movement smoothness during either non-inversion or inversion trials. In non-inversion trials, experts created a tool-tip path of $108.4\pm5.1$ mm, while novices created a path of $111.2\pm4.2$ mm ($p=0.956$, $r=0.01$; 90\% CI $[-12.7\%, +7.8\%]$, TOST $p = 0.024$). In inversion trials, both groups used a longer tool-tip path (experts $139.1\pm6.1$ mm; novices $154.4\pm5.3$ mm; $p = 0.121$, $r = 0.26$; 90\% CI $[-18.9\%, -0.9\%]$, TOST $p = 0.170$). Both groups moved more smoothly in non-inversion trials (experts $-2.45\pm0.12$; novices $-2.41\pm 0.05$; $p=0.784$, $r=0.05$; 90\% CI $[-11.8\%, +7.8\%]$, TOST $p = 0.018$) than inversion trials (experts $-2.70\pm0.12$; novices $-2.83\pm 0.07$; $p=0.371$, $r=0.15$; 90\% CI $[-4.0\%, +13.4\%]$, TOST $p = 0.028$), but there were no between-group differences. Non-inversion path length and smoothness in both trial types were statistically equivalent within $\pm15\%$ of the novice mean; inversion path length was not shown equivalent at this margin. Forces applied to the task board (mean or peak force during trial; peak force at placement) also did not differ between experts and novices in either trial type (all $p \geq 0.352$).

\begin{figure}[!t]
\centerline{\includegraphics[width=\columnwidth]{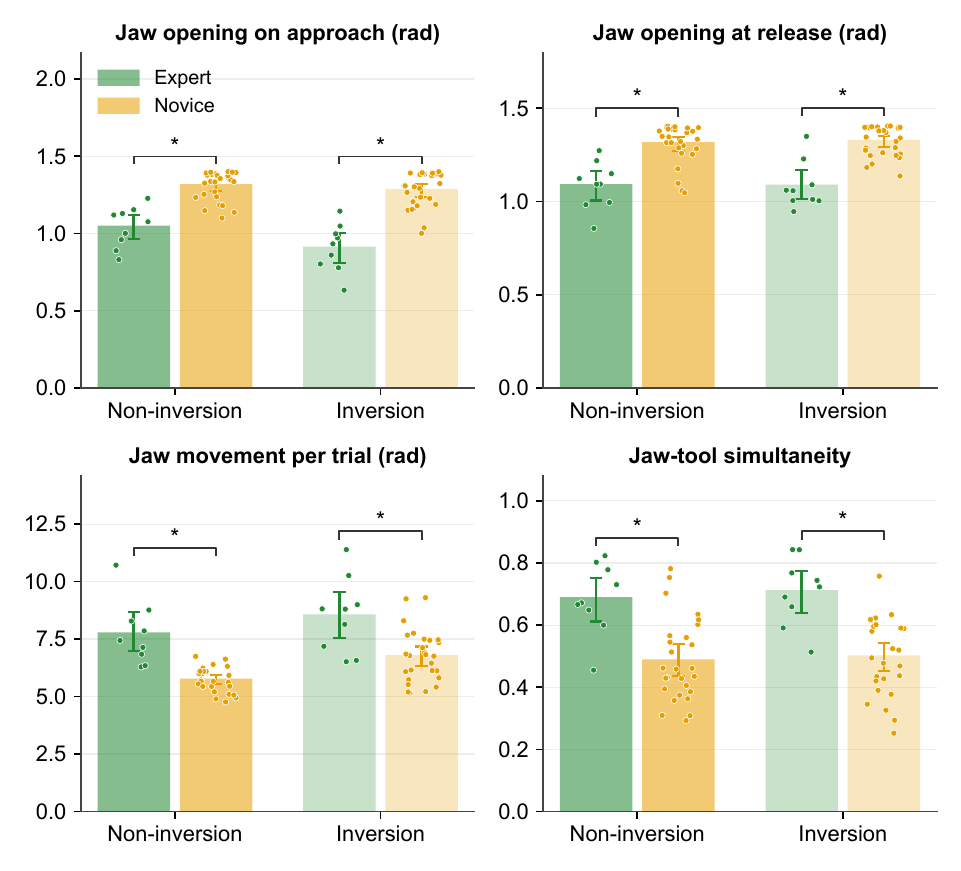}}
\caption{Instrument jaw control metrics for experts and novices during non-inversion (darker bars) and inversion (lighter bars) trials. Starred pairs represent statistically significant differences between groups (Mann-Whitney U). Error bars represent the 95\% confidence interval.}
\label{jaw_metrics}
\end{figure}
\begin{figure*}[!t]
\centerline{\includegraphics[width=\textwidth]{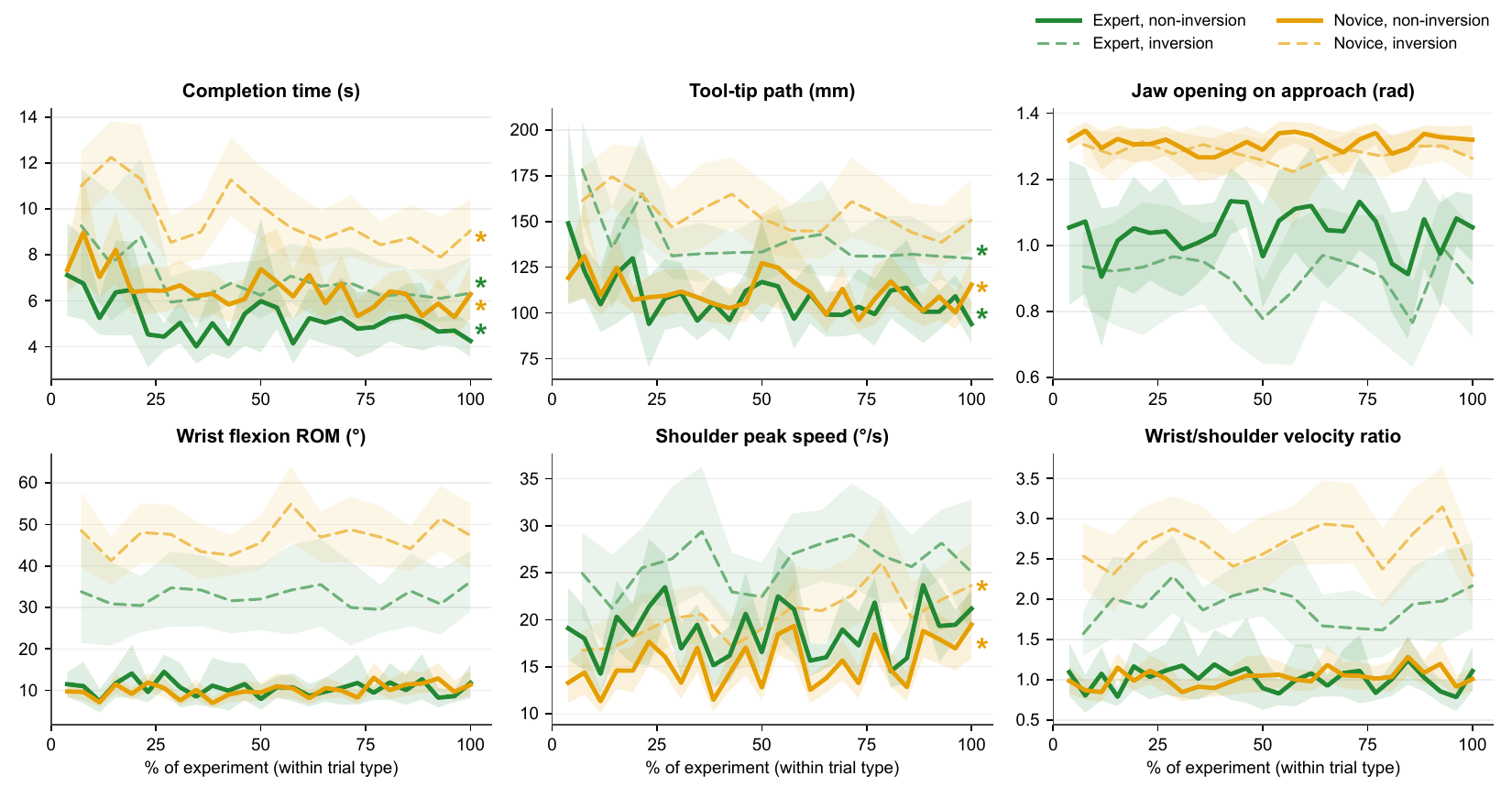}}
\caption{Task performance, instrument, and kinematic metrics over the course of the experiment for experts and novices during non-inversion (darker solid lines) and inversion (lighter dashed lines) trials. Trials are plotted as a percentage of the experiment within each trial type (26 non-inversion and 14 inversion trials), such that the final trial of each type falls at 100\%. Lines represent group means and shaded regions represent the 95\% confidence interval. Stars at the end of a line represent a statistically significant change between the first five and last five trials of that trial type within a group.}

\label{learning}
\end{figure*}
\subsection{Instrument Jaw Control}
Expert and novice users had different strategies for instrument jaw control, which were observed in both non-inversion and inversion trials (Figure~\ref{jaw_metrics}). Experts opened the instrument jaw with smaller aperture as they approached the cylinder in both non-inversion (experts $1.04\pm0.04$ rad; novices $1.31\pm0.02$ rad; $p<0.001$, $r=0.68$) and inversion (experts $0.91\pm0.05$ rad; novices $1.28\pm0.02$ rad; $p<0.001$, $r=0.72$) trials; experts also opened the instrument jaws less when releasing the cylinder in both non-inversion (experts $1.09\pm0.04$ rad; novices $1.31\pm 0.02$ rad; $p<0.001$, $r=0.62$) and inversion (experts $1.08\pm0.04$ rad; novices $1.32\pm 0.02$ rad; $p<0.001$, $r=0.64$) trials. 

During the course of an entire trial, experts moved the jaw more than novices in both non-inversion (experts $7.74\pm 0.46$ rad; novices $5.73\pm0.10$ rad; $p<0.001$, $r=0.70$) and inversion (experts $8.52\pm0.55$ rad; novices $6.75\pm0.22$ rad; $p=0.007$, $r=0.45$) trials. Additionally, experts had a higher proportion of jaw movement happen while the tool tip itself was moving in both non-inversion (experts $0.69\pm0.04$; novices $0.49\pm0.03$; $p=0.001$, $r=0.54$) and inversion (experts $0.71\pm0.04$; novices $0.50\pm0.02$; $p<0.001$, $r=0.59$) trials, and these differences remained after controlling for trial duration (non-inversion: $\rho_{\text{partial}}=0.49$, $p=0.003$; inversion: $\rho_{\text{partial}}=0.41$, $p=0.015$).

\subsection{Within-Session Learning}
Over the 40 trials, experts and novices displayed improvement in certain metrics, while others did not change significantly within the scope of the experiment (Figure~\ref{learning}).  In all expertise levels and trial types, users were significantly faster in the last five than first five trials (experts, non-inversion $\Delta = -1.61$ s; $W = 1$, $p = 0.008$; experts, inversion $\Delta = -1.21$ s; $W = 3$, $p = 0.020$; novices, non-inversion $\Delta = -1.77$ s; $W = 39$, $p < 0.001$; novices, inversion $\Delta = -1.80$ s; $W = 38$, $p < 0.001$). Experts significantly decreased path length in both trial types and novices in non-inversion trials; novice path length in inversion trials did not change significantly (experts, non-inversion $\Delta = -22.0$ mm; $W = 3$, $p = 0.020$; experts, inversion $\Delta = -17.6$ mm; $W = 2$, $p = 0.012$; novices, non-inversion $\Delta = -11.6$ mm; $W = 91$, $p = 0.019$; novices, inversion $\Delta = -11.3$ mm; $W = 116$, $p = 0.079$).

Movement strategy metrics, like jaw opening on approach and wrist flexion ROM, did not significantly change over the course of the experiment. In both of these metrics, no groups had significant differences between the first and last five trials in either trial type (jaw opening on approach: all $p \geq 0.426$; wrist flexion ROM: all $p\geq0.230$).

Over the course of the session, novices increased peak shoulder speed in both trial types (novices, non-inversion $\Delta = +3.3^\circ$/s; $W = 47$, $p < 0.001$; novices, inversion $\Delta = +4.2^\circ$/s; $W = 50$, $p < 0.001$), while experts' peak shoulder speed did not change significantly in either trial type (experts, non-inversion $\Delta = +1.8^\circ$/s; $W = 7$, $p = 0.074$; experts, inversion $\Delta = +1.7^\circ$/s; $W = 10$, $p = 0.164$). The wrist-to-shoulder velocity ratio did not change significantly in either group or trial type (all $p \geq0.084$). 

\section{Discussion}
We found that expert robotic surgeons were differentiable from novice users in motor control and instrument control strategies, and these strategies did not change significantly throughout the forty trials of the experiment. The two groups were not differentiable in performance metrics like path length, movement smoothness, or applied force; rather, the primary differences that did separate the groups were in the way they controlled their arm and hand, and the primary strategy markers, wrist-to-shoulder ratio and jaw–tool simultaneity, remained significant when controlling for trial duration.

Consistent with our hypothesis, experts demonstrated a stronger drive of the proximal joints. They had higher peak acceleration of shoulder plane-of-elevation and elevation in both trial types, higher peak velocity in all three shoulder DoFs in inversion trials, and higher elbow/forearm acceleration in non-inversion trials. Additionally, experts displayed a stabilization of distal joint movements in the more demanding inversion trial. They had a smaller wrist flexion/extension and radial/ulnar deviation ROM and a lower wrist-to-shoulder velocity and acceleration ratio in inversion trials only. In non-inversion trials, however, experts had higher wrist radial/ulnar ROM and velocity, indicating that distal stabilization is demand-dependent. 

Experts used a distinct strategy for control of the instrument jaws, performing a larger proportion of instrument opening simultaneously with tool movement and opening the jaws to a smaller aperture on approach and release. 

We expected novices, but not experts, to adapt their motor control strategies throughout the course of the study. This was partially correct: both groups improved in task performance metrics such as completion time and tool-tip path length, and novices increased peak shoulder speed, but neither experts nor novices changed significantly in wrist ROM, wrist-to-shoulder ratio, or jaw opening on approach.

\subsection{Motor Control Strategies}
The difference between experts and novices in joint control strategy was not uniform across the arm, and at the wrist it depended on the demands of the task. In the more complex inversion trials, experts did have a smaller wrist ROM and lower wrist-to-shoulder ratio as compared to novices; however, in non-inversion trials, experts had higher ROM and peak velocity in wrist radial/ulnar deviation. This indicates that rather than generally suppressing wrist movement, experts selectively allocate it to fine control, using the shoulder and elbow for transport and the forearm for gross reorientation. In the music literature, this selective recruitment of distal joints is a known marker of expertise -- expert cellists have performance degradation in their bowing with simulated freezing of the wrist, but novices do not \cite{Verrel2014ArticulatedBowing}; expert pianists shift towards more proximal joint usage when the tempo and force demands of a piece increase \cite{Furuya2013FlexibilityPerformance}. Notably, this is the inverse of the distal `freezing' characteristic of early learning \cite{Bernstein1967TheMovements, Guimaraes2020FreezingReview}; here, the novices moved distal joints more than experts.

This differentiated motor strategy in teleoperation is consistent with experts having learned the kinematics of the surgeon-side manipulator. Wrist flexion and deviation create tool orientation changes through the gimbal of the surgeon-side manipulator; shoulder and elbow motion change the tool position. The inversion motion required in this study could be accomplished by a clean forearm rotation and did not require much wrist involvement, which experts appeared to exploit. Experts drove forearm pronation/supination with higher peak acceleration in non-inversion trials; in inversion trials, forearm acceleration and velocity did not differ significantly between groups while wrist ROM did. This is consistent with experts achieving inversion trial reorientation without extra wrist involvement or greater forearm drive. 

In previous work, Nisky et al. demonstrated that experts better coordinate joint variability to stabilize the hand endpoint during teleoperation, and, as opposed to novices, have greater stability during teleoperation than in freehand motions \cite{Nisky2013ASurgery, Nisky2014UncontrolledNovices}. That analysis treated the arm as a single redundant system; we extend that work by examining which joints are primarily responsible for that stabilization. Our findings suggest that experts control variability by driving through proximal joints and selectively stabilizing the distal wrist.

Experts did complete inversion trials more quickly than novices, which partially confounds the higher peak velocity and acceleration in proximal joints in those trials. However, the lower wrist-to-shoulder ratio in experts in inversion trials demonstrates that even though the entire trial was faster, the distribution of movement throughout the arm differed, and this difference persisted after controlling for trial duration (partial Spearman). Novices, on the other hand, became faster proximally over the session without reorganizing distally, as discussed in Section IV.C.

\subsection{Instrument Control Strategies}
Traditional RMIS training curricula tend to score metrics that are related to economy of motion, such as tool-tip path length and movement smoothness \cite{Tausch2012ContentTracker, Smith2014FundamentalsDevelopment}. In this study, experts and novices did not differ significantly in these metrics, and in non-inversion trials, path length and smoothness were statistically equivalent within $\pm15\%$. Inversion path length was the only metric not shown as equivalent at this margin; its 90\% CI favored experts by at most 19\%. This may have been partially due to the geometry of the task -- the required path for each trial was relatively short and non-complex, limiting the descriptive power of path length and movement smoothness. Where experts and novices did differ was in how they controlled the instrument jaw and how frequently they made errors that involved dropping the cylinder. From video review, these drop errors were primarily the result of poor tool-tip trajectory planning rather than insufficient jaw use: a typical drop involved collision between the cylinder and peg that pushed the cylinder out of the instrument jaws, or a depth perception error that resulted in the cylinder being placed in front of or behind the peg. These errors appeared to be the consequence of strategy miscalculations rather than biomechanical differences between groups.

Experts had a distinct jaw control strategy from novices; specifically, they opened the jaw to a smaller aperture on approach and release of the cylinder, whereas novices opened the jaws to near maximum aperture regardless of the demands of the task. In natural grasping movements, grip aperture scales to the size of the target object \cite{Jeannerod1984TheMovements}, and children tend to overshoot this grasp size in early development and scale it down with maturity \cite{Kuhtz-Buschbeck1998DevelopmentStudy}. Previous work on the grasp aperture dynamics of the da Vinci Surgical System gripper has demonstrated that, with appropriate gripper scaling, teleoperated grasping maintains this natural aperture control dynamic, rendering the system transparent to human users \cite{Milstein2018Human-centeredSystem}. Additionally, transmission delays between commands and motion in teleoperation degrade this natural grasping behavior \cite{Afgin2017VisuomotorDelays}. Our results suggest that this natural, object-scaled aperture control that is characteristic of a transparent teleoperated system is not automatically used by novices, but is a skill that develops with teleoperation experience.

Furthermore, experts performed a greater proportion of jaw movement in tandem with tool-tip translation, whereas novices tended to alternate between tool translation and jaw opening or closing; this difference persisted after controlling for trial duration. Natural reach-to-grasp movements are characterized by similar coupling of transport and grip preparation \cite{Jeannerod1984TheMovements}, and development of this simultaneity is a marker of maturing grasp behavior during childhood development \cite{Kuhtz-Buschbeck1998DevelopmentStudy}. The combination of jaw aperture and tool coordination behavior suggests that expert users have adopted a more mature, naturalistic grasping paradigm when using the gripper of a surgical robot, while novices' wide-grasp, staggered-movement gripping strategy more closely resembles patterns of motor control seen in early development.

\subsection{Within-Session Learning}
Throughout the experimental session, both experts and novices decreased the amount of time it took to complete both types of trials. Additionally, experts decreased the total path length used in both trial types, and novices in non-inversion trials. These metrics are in part related to familiarity with the task at hand, rather than underlying modifications of motor control strategy. Novices also increased their peak shoulder speed in both trial types, which was the only joint-level change consistent with our expectation of novice adaptation; because novices also completed trials faster by the end of the study, this may reflect overall faster task completion rather than strategy changes.

Both experts and novices remained consistent in most metrics relating to underlying motor control strategy. Neither group had any significant change in jaw opening on approach, wrist flexion ROM, or the wrist-to-shoulder velocity ratio throughout the study, and experts did not have any significant change in peak shoulder speed. This is consistent with prior work in surgical training, as implicit gains in basic task performance are made with rote repetition, but strategy change in the short term requires explicit instruction or targeted feedback \cite{Gale2026EffectTask}. Development towards more ``expert-like" articular strategy will eventually occur as novices gain experience and comfort with a teleoperated surgical robotic system, but whether these gains can be accelerated with explicit, biomechanically targeted feedback remains to be explored.

\subsection{Limitations and Future Work}
This study was limited in its assessment of naturalistic expert motion by the restrictions placed on the task to ensure it was sufficiently simple to allow novices to succeed. During the study, experts expressed frustration at having to complete the task unimanually, not being allowed to clutch, and not being able to move the camera to visualize the back of the task board. The signature of expert movement that we observed arose despite these limitations on expert movement; a study that allows experts to move more similarly to operating room conditions may alter, and potentially increase, the differences between groups observed here. Additionally, this study was conducted on a single, non-clinical task, with a single robotic system, with static motion scaling parameters. The generalization of these results to other systems and tasks remains to be tested. Also, due to the difficulty of recruiting expert teleoperators, our sample size of expert surgeons was limited ($n = 9$) and effect sizes were medium. Replication with a larger cohort of experts would be warranted.

Lastly, these results are largely observational, as novices were not prompted to change their biomechanics during this study. However, we have posited that biomechanically-informed training may increase the speed and quality of learning of RMIS in novice users, and we have also demonstrated that there is a biomechanical signature of expertise. The next step in this work is to design a biomechanically-inspired training program and compare performance outcomes of novices who are given biomechanical feedback to those who are given more traditional performance feedback. This comparison would be validated against an outcome measure independent of any performance feedback, as trainees reliably improve in the metric on which they are cued. Having established that a stable biomechanical signature of expertise exists, the next step is to examine whether it can function as a training parameter.

\section{Conclusions}
Traditional training for RMIS examines just instrument metrics and leaves the surgeon's behavior unexamined; we sought to find evidence of teleoperation expertise in the movements of experts. We tracked upper-limb biomechanics in seven joint DoFs for nine expert robotic surgeons and 27 complete novices during a non-clinical teleoperated task. We found that experts drove the shoulder with higher peak velocity and acceleration as compared to novices; additionally, in trials that required gross orientation changes, experts confined the wrist to a smaller range of motion. Experts also displayed more naturalistic patterns of instrument jaw control, opening the jaws with smaller aperture and moving the jaw simultaneously with the tool tip as compared to novices. These movement signatures were largely stable over the course of the study, suggesting a mark of expertise rather than transient behavioral patterns.

The results of this study suggest the inclusion of surgical training approaches that diverge from traditional methodology. A future training paradigm that explicitly prompts motor control behaviors, like wrist movement allocation or instrument jaw control, may result in more rapid or robust skill acquisition. These findings also have implications for the design of future teleoperation interfaces. Our results suggest that experts have learned the kinematic mapping between their own arm and the instrument tip and use it to their advantage, so parameters of that mapping, such as motion scaling, gripper scaling, and which joints are responsible for orientation changes, could be adjusted to encourage expert-like strategies in novice users. Additionally, autonomous surgical robots are frequently trained on expert demonstrations recorded at the tool tip; our results indicate that valuable information about expertise is also encoded in the upper-limb biomechanics of the operator, which is not captured by instrument kinematics alone. These findings merit further study into biomechanics as a surgical training tool and a design input for human-robot interfaces.

\section{Acknowledgments}
The authors would like to thank Dr. Carmichael Ong and Dr. Scott Delp for assistance with OpenSim, and Dr. Carla Pugh and her research group for feedback on study design.
\bibliographystyle{IEEEtran}
\bibliography{bstctl, references}

@IEEEtranBSTCTL{BSTcontrol,
  CTLuse_forced_etal       = "yes",
  CTLmax_names_forced_etal = "3",
  CTLnames_show_etal       = "3",
  CTLdash_repeated_names   = "no"
}

@misc{Gale2026FineExpertiseArxiv,
  author = {Gale, Mary Kate and Shobayashi, Shujiro and Satpathy, Sangeet and Davidor, Nitsan and Nisky, Ilana and Okamura, Allison M.},
  title  = {Fine Wrist Control as a Marker of Surgical Teleoperation Expertise},
  year   = {2026},
  note   = {arXiv:2609.27160}
}

@inproceedings{Nisky2013ASurgery,
    title = {{A framework for analysis of surgeon arm posture variability in robot-assisted surgery}},
    year = {2013},
    booktitle = {IEEE International Conference on Robotics and Automation},
    author = {Nisky, Ilana and Hsieh, Michael H. and Okamura, Allison M.},
    pages = {245--251},
    address = {Karlsruhe, Germany},
    doi = {10.1109/ICRA.2013.6630583},
    issn = {10504729}
}

@inproceedings{Kazanzides2014AnSystem,
    title = {{An open-source research kit for the da Vinci{\textregistered} Surgical System}},
    year = {2014},
    booktitle = {IEEE International Conference on Robotics and Automation},
    author = {Kazanzides, Peter and Chen, Zihan and Deguet, Anton and Fischer, Gregory S and Taylor, Russell H and DiMaio, Simon P},
    number = {},
    pages = {6434--6439},
    volume = {},
    doi = {10.1109/ICRA.2014.6907809}
}

@article{Buzzi2019AnTelemanipulation,
    title = {{An uncontrolled manifold analysis of arm joint variability in virtual planar position and orientation telemanipulation}},
    year = {2019},
    journal = {IEEE Transactions on Biomedical Engineering},
    author = {Buzzi, Jacopo and De Momi, Elena and Nisky, Ilana},
    number = {2},
    pages = {391--402},
    volume = {66},
    doi = {10.1109/TBME.2018.2842458},
    issn = {15582531}
}

@article{Huffman2021AreProficiency,
    title = {{Are current credentialing requirements for robotic surgery adequate to ensure surgeon proficiency?}},
    year = {2021},
    journal = {Surgical Endoscopy},
    author = {Huffman, Elizabeth M. and Rosen, Seth A. and Levy, Jeffrey S. and Martino, Martin A. and Stefanidis, Dimitrios},
    number = {5},
    pages = {2104--2109},
    volume = {35},
    doi = {10.1007/s00464-020-07608-2},
    issn = {14322218}
}

@article{Verrel2014ArticulatedBowing,
    title = {{Articulated coordination of the right arm underlies control of bow parameters and quick bow reversals in skilled cello bowing}},
    year = {2014},
    journal = {Frontiers in Psychology},
    author = {Verrel, Julius and Woollacott, Marjorie and Lindenberger, Ulman},
    number = {},
    pages = {885},
    volume = {5},
    doi = {10.3389/fpsyg.2014.00885},
    issn = {16641078}
}

@book{Winter2009BiomechanicsMovement,
    title = {{Biomechanics and Motor Control of Human Movement}},
    year = {2009},
    booktitle = {Biomechanics and Motor Control of Human Movement: Fourth Edition},
    author = {Winter, David A.},
    edition = {4th ed.},
    publisher = {Wiley},
    doi = {10.1002/9780470549148}
}

@article{Tausch2012ContentTracker,
    title = {{Content and construct validation of a robotic surgery curriculum using an electromagnetic instrument tracker}},
    year = {2012},
    journal = {Journal of Urology},
    author = {Tausch, Timothy J. and Kowalewski, Timothy M. and White, Lee W. and McDonough, Patrick S. and Brand, Timothy C. and Lendvay, Thomas S.},
    number = {3},
    pages = {919--923},
    volume = {188},
    doi = {10.1016/j.juro.2012.05.005},
    issn = {00225347}
}

@article{Benjamini1995ControllingTesting,
    title = {{Controlling the false discovery rate: A practical and powerful approach to multiple testing}},
    year = {1995},
    journal = {Journal of the Royal Statistical Society Series B: Statistical Methodology},
    author = {Benjamini, Yoav and Hochberg, Yosef},
    number = {1},
    pages = {289--300},
    volume = {57},
    doi = {10.1111/j.2517-6161.1995.tb02031.x},
    issn = {1369-7412}
}

@article{Kuhtz-Buschbeck1998DevelopmentStudy,
    title = {{Development of prehension movements in children: A kinematic study}},
    year = {1998},
    journal = {Experimental Brain Research},
    author = {Kuhtz-Buschbeck, J. P. and Stolze, H. and J{\"{o}}hnk, K. and Boczek-Funcke, A. and Illert, M.},
    number = {4},
    pages = {424--432},
    volume = {122},
    doi = {10.1007/s002210050530},
    issn = {00144819}
}

@article{Lee2017DoesSurgery,
    title = {{Does a robotic surgery approach offer optimal ergonomics to gynecologic surgeons?: A comprehensive ergonomics survey study in gynecologic robotic surgery}},
    year = {2017},
    journal = {Journal of Gynecologic Oncology},
    author = {Lee, Mija Ruth and Lee, Gyusung Isaiah},
    number = {5},
    pages = {e70},
    volume = {28},
    doi = {10.3802/jgo.2017.28.e70},
    issn = {20050399}
}

@article{Gale2026EffectTask,
    title = {{Effect of performance feedback timing on motor learning for a surgical training task}},
    year = {2026},
    journal = {IEEE Transactions on Biomedical Engineering},
    author = {Gale, Mary Kate and Baker-Matsuoka, Kailana and Nisky, Ilana and Okamura, Allison M.},
    number = {6},
    pages = {2044--2053},
    volume = {73},
    doi = {10.1109/TBME.2025.3621106},
    issn = {15582531}
}

@article{Nisky2014EffectsSurgeons,
    title = {{Effects of robotic manipulators on movements of novices and surgeons}},
    year = {2014},
    journal = {Surgical Endoscopy},
    author = {Nisky, Ilana and Okamura, Allison M. and Hsieh, Michael H.},
    number = {7},
    pages = {2145--2158},
    volume = {28},
    doi = {10.1007/s00464-014-3446-5},
    issn = {14322218}
}

@article{Vuong2025EffectsTask,
    title = {{Effects of wrist-worn haptic feedback on force accuracy and task speed during a teleoperated robotic surgery task}},
    year = {2025},
    journal = {IEEE Robotics and Automation Letters},
    author = {Vuong, Brian B. and Davidson, Josie and Cheon, Sangheui and Cho, Kyujin and Okamura, Allison M.},
    number = {12},
    pages = {12923--12930},
    volume = {10},
    doi = {10.1109/LRA.2025.3626226},
    issn = {23773766}
}

@article{Restaino2026ERGOSurvey,
    title = {{ERGO (ERGonomics in the Operating room) study: A cross-sectional international online survey}},
    year = {2026},
    journal = {Surgery},
    author = {Restaino, Stefano and Crivellaro, Nicoletta and Paparcura, Federico and Pellino, Gianluca and Podda, Mauro and Poli, Alice and Pellecchia, Giulia and Arcieri, Martina and Perelli, Federica and D'Indinosante, Marco and Ielpo, Benedetto and Di Martino, Marcello and Scambia, Giovanni and Driul, Lorenza and Vizzielli, Giuseppe and Pata, Francesco and Martino, Marcello Di and Roesel, Raffaello and Muratore, Andrea and Giuseppe, Esposito and Bains, Lovenish and Dulskas, Audriys and Olmi, Stefano and Bella, Annamaria Di and Galandarov, Vagif and Pinotti, Enrico and Uprak, Tevfik Kivilcim and Kovacevic, Bojan and Emile, Sameh Hany and Ibrahimli, Aysuna Galandarova and Mu{\~{n}}oz-Cruzado, Virginia Durán and Luzzi, Andrea Pierre and Ibrahimli, Arturan and Mulita, Francesk and Vailas, Michail and Delis, Spiros and Dinuzzi, Vincenza Paola and Shahbalayeva, Aytaj and Gerogiannis, Ioannis N. and Soggiu, Fiammetta and Yalkin, Omer and Calu, Valentin and Est{\'{e}}vez, Sergio M. and Aiolfi, Alberto and Curro, Giuseppe and Uzunoglu, Mustafa Y. and Wani, Ajaz Ahmed and Stoian, Alexandru Rares and D'Acapito, Fabrizio and Samadov, Elgun and Cillara, Nicola and Inama, Marco and Calvo, Mikel Prieto and Mansour, Ahmed Mohammed and De Santibanes, Martin and Akhmeteli, Lali and Felsenreich, Daniel Moritz and Zuin, Matteo and Ortenzi, Monica and Giuffrida, Mario and Medappil, Noushif and Komaei, Iman and Giordano, Alessio and Beristain-Hernandez, Jose Luis and Martinez Velazquez, Maria Jose and Mohamed Ali, Chaouch Mohamed and Magnoli, Matteo and Chik, Ian and De Simone, Belinda and Gonfa, Kebebe Bekele and Ayele, Henok Teshome and Gupta, Amit and Rodriguez Vargas, Carolina Maria and Morelli, Luca and Colombari, Renan Carlo and Jovine, Elio and Mohammed, Yeneneh Yirga and Verras, Georgios and Mendoza-Moreno, Fernando and Fransvea, Pietro and Shenkutie, Wegene Tadesse and Sydorchuk, Ruslan and Ammendola, Michele and Chooklin, Serge and Sydorchuk, Larysa and Balla, Andrea and Turri, Giulia and Mohamad, Ikhwan Sani and Alayande, Barnabas Tobi and Veroux, Massimiliano and Fontana, Tommaso and Matias-Garcia, Belen and Koronakis, Nikolaos and Biloslavo, Alan and Elghadban, Hosam M. and Aregawi, Alazar Berhe and Gessesse, Gessesse and Moges, Tadesse Girma and Noel, Colin Byron and Reid, Rebecca and Ascari, Francesca and Ioannidis, Argyrios and Bono, Dario and Synekidou, Eirini and Sydorchuk, Oleg I. and G{\"{u}}ell, Dolors and Ko{\v{s}}ir, Jurij A. and Salvador Roses, Helena and Cianci, Stefano and Ferrigno, Pia and Sotiropoulou, Maria and Ansar, Mehwish and Picchetto, Andrea and Bogani, Giorgio and Bruno, Matteo and Losapio, Stefania and Sparavigna, Marco and Petrakis, Georgios and Mazzera, Ilaria and Previtera, Francesca and Sala, Alessia and Bonassisa, Silvia and Tius, Veronica and Stampini, Viviana and Martinelli, Canio and Mondo, Alessandro and Scaglione, Salvatore and Ansaloni, Luca and Andreuccetti, Jacopo and Mazza, Mattia and Arcarese, Giorgio and Correia De Sa, Tiago and Vacca, Lorenzo and Rumolo, Valerio and Peloso, Andrea and Tarascio, Mattia and Sidiropoulou, Zacharoula and Christodoulou, Prokopis and Barranquero, Alberto G. and Bianchi, Valentina and Aquino, Carmen Imma and Kara, Yasin and Martins, Martins R. and Brisinda, Giuseppe and Morici, Riccardo and Epis, Lorenzo and Raimondo, Diego and Anestiadou, Elissavet and Giannini, Andrea and Cannistra', Marco and Pio, Luca and Romano, Fabrizio and Bacchiocchi, Giulia and Rodr{\'{i}}guez, Agustín E. and Ianieri, Manuel Maria and Santoliquido, Matteo and Santicchia, Maria Sara and Sydorchuk, Andrii and Pavone, Matteo and Frountzas, Maximos and Mohamed, Rifat Ramadan Mussa and Ioannidis, Orestis and Giustizieri, Ugo and Principi, Giulia and Guida, Andrea M. and Lucarini, Alessio and Baroni, Alessandro and Ayalew, Alem Mekete and Ullah, Kaleem and Divizia, Andrea and Cuman, Margherita and Brucchi, Francesco and Goglia, Marta and Zelic, Marko and Garzali, Ibrahim Umar and Cassese, Gianluca and Romito, Ilaria and Clementi, Marco and Galleano, Raffaele and Demetrashvili, Zaza and Ferrari, Davide and Cianci, Pasquale and Kryvoruchko, Igor A. and Bala, Miklosh and Occhiali, Tommaso and De Vitis, Luigi and Verdi, Daunia and Julianov, Alexander and Schizas, Dimitrios and Martines, Gennaro and Medas, Fabio and Manfredini, Magda and Papadopoulos, Aristeidis and Shelat, Vishal G. and Lasithiotakis, Konstantinos and Violante, Tommaso and Milani, Michela and Valori, Eleonora and Colagiorgio, Sofia and Finelli, Angelo and Casarotti, Carolina and Ferrara, Francesco and Conte, Luigi Eduardo and Diez-Alonso, Manuel and Manoochehri, Farshad and Bonavina, Giulia and Assefa, Rahel Abebayehu and Kerasidou, Ourania and Bulfoni, Alessandro and Libretti, Alessandro and Casoni Pattacini, Gianmaria and Lagan{\`{a}}, Antonio Simone and Rizzello, Mario and Bonavina, Luigi and Molica, Serena and Moggia, Elisabetta and Getachew, Ayenachew and Piscitelli, Giovanni and Graziano, Annalisa and Bondonno, Gianmarco and Farazi-Chongouki, Christos and Bergna, Alessandro and Pertile, Davide and Frontali, Alice and Trotta, Manuela and Fassari, Alessia and Di Lorenzo, Giovanni and Angullo, Tesfatsion and Souadka, Amine and Khalifeh, Nouf M. and Carbone, Fabio and Iavazzo, Christos and Fazio, Federico and Chiad{\`{o}} Piat, Francesca and Arroyo Murillo, Gabriela Aracelly and Di Grado, Grazia Laura and Khamees, Almu'atasim and Viscosi, Antonino and Suzzi, Laura and Calini, Giacomo and Esu, Federica and Diyani, Jehangir and Raimondo, Ivano and Lauro, Roberto and Gananadha Gananadha, Sivakumar and Marasciulo, Francesco and Pellicciaro, Marco and Piozzi, Guglielmo Niccolò and Younis, Muhammad Umar and Saladino, Edoardo and Taglietti, Lucio and Reitano, Elisa and Furbetta, Niccolò and Grossi, Ugo and Arrigo, Davide and Ottaviani, Martina and Ali, Syed Muhammad and Picardi, Biagio and Tirelli, Flavio and Tomasoni, Chiara and Merlini, David Alessio and Biasioli, Anna and Turatello, Giulia and Garulli, Gian Luca and Cal{\`{o}}, Beppe and Velluti, Francesco and Degano, Matilde and Bhatti, Hamza Waqar and Di Dio, Michele and Petagna, Lorenzo and Orlando, Francesco and Mirenda, Giuseppe and Toro, Adriana and Toro, Isidoro and Sassi Simon, Luciana and Lesko, Dusan and Ibrahima, Sall and Cavallero, Camilla and Nair, Prashant Girijavallabhan and Delogu, Daniele and Yuruk, Shaban Mustafa and Bayhan, Hüseyin and Gomes, Carlos Augusto and Metaferia, Yonas J. and Quispe Cruz, Darwin Artidoro and Savchuk, Artem and Novara, Lorenzo and Borroni, Giacomo and MacHairas, Nikolaos and Barugola, Giuliano and Di Franco, Gregorio and Panyko, Arpád and Yang, Wah and Cracco, Francesco and Cicogna, Stefania and Ceresoli, Marco and Pouwels, Sjaak and Lostoridis, Eftychios and Carignano, Silvia and Nodari, Laura and Roscio, Francesco and Favi, Francesco and Dorovinis, Panagiotis and Pace, Luca and Atanasov, Boyko and Saroglu, Azize and Zarnescu, Narcis Octavian and Boroni, Giovanni and Nacion, Aeris Jane D. and Petelytskyi, Oleg and Cherchi, Vittorio Alessandro and Rossi, Stefano and Zarnescu, Eugenia Claudia and Scoletta, Andrea and Michalopoulos, Nikolaos and Papadoliopoulou, Maria and Costea, Radu V. and Kykalos, Stylianos and Rompianesi, Gianluca and Bini, Roberto and Moratti, Mattia and Comandatore, Annalisa and Troian, Marina and Montemurro, Nicola and Siragusa, Leandro and Fallani, Guido and Prata, Francesco and Papalia, Rocco and Pasculli, Alessandro and Morabito, Marika and Losurdo, Pasquale and De Carlis, Riccardo and Cerchione, Raffaele and Coppola, Alessandro and Salvi, Giulia and Farolfi, Tommaso and Fiorillo, Claudio and Papini, Piermarco and Cammarata, Roberto and Brozzetti, Stefania and Fico, Valeria and Perali, Carolina and Chamzin, Alexandros and Fabbi, Manrica and Aprile, Vittorio and Annicchiarico, Alfredo and Iodice, Alessandra and Capozucco, Alessandro and Pappalardo, Vincenzo and Gachabayov, Mahir and Labanca, Luca and Andrianello, Stefano and Poillucci, Gaetano and Carbone, Ludovico and Romanzi, Andrea and Ioia, Giovanna and Materazzo, Marco and D'Alterio, Chiara and Eskiu, Denisa and Vanni, Gianluca and Barone, Mirko and Zambon, Martina and Gallo, Gaetano and Curcio, Silvia and Syllaios, Athanasios and Katsaros, Ioannis and Doudakmanis, Christos and Davakis, Spyridon and Korovesis, Georgios and Papamattheou, Eleni and Vescio, Francesca and Granese, Roberta and Di Buono, Giuseppe and Ammerata, Giorgio and Mazzarella, Gennaro and Tsakiridis, Ioannis and Dagklis, Themistoklis and Buonomo, Oreste Claudio and Raffone, Antonio and Marra, Angelo A. and Neola, Daniele and Vetrella, Martino and Lai, Emanuele and Manatakis, Dimitrios K. and Di Cesare, Ludovica and Rovere, Giuseppe and Epifani, Virginia and Tsakiridis, Nikolaos and Fantozzi, Chiara and Linardoutsos, Dimitrios and Popentiu, Adrian I. and Scheiterle, Maximilian and Ferracci, Federica and Crocetti, Daniele and Halimi, Asif and Baili, Efstratia and Rodrigues, Pablo Duarte and Mastella, Federica and Petrucciani, Niccolo and Zigiotto, Daniele and Rosa, Fausto and Iacobone, Maurizio and Olivier, James B. and Kampouroglou, Georgios and Rashid, Arshad and Benzoni, Enrico and Faillace, Giuseppe and Argenio, Giulio and Sofi, Junaid and Brillantino, Antonio and Moletta, Lucia and Smart, Neil James and Colombo, Francesco and Conti, Luigi and Marino, Marco V. and Col{\'{a}}s-Ruiz, Enrique and Mart{\'{i}}n-Del-Olmo, Juan Carlos and Vigorita, Vincenzo and Ortega, Irene and Martinez-Mier, Gustavo and Smith Singares, Eduardo and Scaringi, Stefano and De Nobili, Giovanni and Marino, Fabio and Zuolo, Michele and Visag-Castillo, Victor and Panaccio, Paolo and Montuori, Mauro and G{\"{o}}ktepe, Berk and Celentano, Valerio and Galiffa, Giampaolo and Neri, Ignacio and Cruz, Rodrigo and Tallon-Aguilar, Luis and Jim{\'{e}}nez Carneros, Virginia and Davies, Justin and Schlottmann, Francisco and Asbun, Domenech and Keller, Deborah S. and Agresta, Ferdinando and Rollo, Giovanni and Nigri, Giuseppe and Giuliani, Antonio and De Andr{\'{e}}s-Asenjo, Beatriz and Ramos-De-La-Medina, Antonio and Awad, Ahmed K. and Nicolae, Gica and Pagano, Gianluca and Ferrario, Luca and Marenco, Davide and Cordera, Fernando and Serradilla-Mart{\'{i}}n, Mario and Morales-Conde, Salvador and Blanco-Antona, Francisco and Monrabal Lezama, Manuela and Salvans, Silvia and Nari, Gustavo Adrian and Bal{\c{c}}in, Özkan and Morales, Emilio and Chiappetta, Sonja and Mendoza, April E. and Ribeiro Junior, Marcelo A.F. and Fonseca, Vinicius Cordeiro and Sessa, Luca and Pe{\~{n}}a Ros, Emilio and Moro-Valdezate, David and Sartori, Alberto and Tsiourva, Evangelia Ioanna and Ruteg{\aa}rd, Martin and Lemma, Maria and Sal{\"{o}}, Martin and Chia, Chi Fung and Tolonen, Matti and Curella, Luciano and Palaz{\'{o}}nb Bellver, Pedro and Jovanovic, Branislav and Martin-Martin, Gonzalo P. and Saura Garcia, Laura and Reinke, Caroline E. and Pejanovic Jovanovic, Jelena and Pierobon, Elisa Sefora and Reccia, Isabella and Sambucci, Daniele and Perra, Teresa and Porcu, Alberto and Li Causi, Francesco Saverio and Martinelli, Fabio and Pirozzi, Nello and Sofi, Atehar Rasool and De Padua, Cristina and Iannone, Immacolata and Guerci, Claudio and Botelho, Pedro and P{\'{e}}rez-Bert{\'{o}}lez, Sonia and Giordano, Luca and De Rosa, Michele and Salamea, Juan Carlos and Bernescu, Irina and Bellido-Luque, Juan and Marino, Annarita and Charalabopoulos, Alexandros and Antonacci, Nicola and Lancellotti, Francesco and Bertilone, Elisa and Rocca, Aldo and Nawawi, Abrar Youssef and Sasia, Diego and Corallino, Diletta and Colucci, Gianluca and Fidoshev, Iliya and Voon, Kelvin and Gordini, Luca and Aljaiuossi, Osama Iyad and Awad, Selmy S. and Tsilivigkos, Christos and De Luca, Giuseppe Massimiliano and Toure, Alpha O. and Mehmood, Haseeb and Dajti, Irida and Tosi, Marco and Neri, Ilaria and Castaldi, Antonio and Costanzi, Andrea and Maraska, Fatlum and Vistoli, Fabio and Douka, Eleftheria and Lainez, Mario and Fleres, Francesco and Gianazza, Simone and Di Martino, Jessica and Sahnan, Kapil and Marinis, Athanasios and Cannavo, Maurizio and Gravante, Gianpiero and Balaguer, Cristina and Shalaby, Mostafa and Iacomino, Alessandro and Di Filippo, Giacomo and Rodriguez-Lopez, Mario and Dziakova, Jana and Tebala, Giovanni D. and Perrone, Gennaro and Frazzetta, Giuseppe and Ortiz De Guzm{\'{a}}n, Sara and Turolo, Cecilia and Saponara, Stefania and Fernicola, Agostino and Sartarelli, Lodovico and Cestaro, Giovanni and Cervellera, Maurizio and Tonini, Valeria and Litvin, Andrei and Al Najami, Issam and Meyer, Jeremy and Triantafyllidis, Ioannis and Valtou, Maria and Aitsidou, Souzana and Spiezio, Giovanni and Tutino, Roberta and Lampoura, Theodora and Trigo Silvestre, Miguel and Bollino, Ruggero and Luppi, Davide and Andriola, Valeria and Colak, Elif and Lombisani, Andrea and Isik, Arda and Margaris, Ioannis and Mylonakis, Adam and Tapia-Herrero, Ana María and Avgerinos, Rafail and Desio, Matteo and Zarrou, Georgia and Ausania, Fabio and Gonz{\'{a}}lez-Ab{\'{o}}s, Carolina and Keramida, Myrto D. and Pontecorvi, Emanuele and Silvestri, Vania and Panico, Giovanni and Mandi, Draga Maria and Inteti, Kamalesh and Ilie-Petrov, Andreea C. and Scollica, Michela Carmela and Popa, Andrei and Puglisi, Silvana Bernadetta and Sorrentino, Felice and Episodio, Kevin and Berevoescu, Nicolae Iustin and Angelico, Roberta and Molfino, Sarah and Hirano Hirano, Elcio Shiyoiti and Cioffi, Stefano Piero Bernardo and Kapsampelis, Panagiotis and Bekos, Christos and Oragano, Luigi and Hrau, Rafael Garatea and Von Wunster, Silvia and Leivaditis, Vasileios and Kok, Kenneth Yuh Yen and Giorgi, Matteo and Carvas, João Miguel and Demirli Atici, Semra and Dimitrov, Evgeni and Rany, Aoun and Orecchia, Luca and Kavalakat, Alfie J. and Ranucci, Maria Chiara and D'Ugo, Stefano and Salvetti, Francesco and Korkolis, Dimitris and Mihanovic, Jakov and Omarov, Nail and Gonsaga, Ricardo Alessandro and Palomba, Giuseppe and Seretis, Charalampos and Porpora, Maria Grazia and Iaccio, Angela and Sousa, Alvaro Francisco and Ottaviani, Luca and Rauf, Fatima and Florio, Gaetano and Singh, Sweta and Shah, Pritik A. and Alherz, Mohammad and Agarwal, Ishita and Kema, Arshad R. and Pederiva, Federica and Pachl, Max J. and Fok, Matthew and Byrnes, Kevin Gerard and Raja, G. and Croghan, Stefanie M. and Spartalis, Michael and Moncy, Aneena A. and Spartalis, Eleftherios and Valanci-Aroesty, Sofia and Connelly, Tara M. and Feeney, Kaylem M. and Cerovac, Anis and Abuzaid, Gasak Mustafa and Bhaskar K, Monika and Bereshchenko, Valentin and Morciano, Andrea and Riboni, Cristiana and Ubom, Akaninyene Eseme and Aghamaliyev, Ughur and Centini, Gabriele and Avella, Pasquale and Meric, Serhat and Oh, Ke En and Chowdhury, Sharfuddin and Das, Niloy and Issa, Mohamed Talaat and Naiem, Mohamed Eltayeb and Ramia, Jose M. and Turluianu, Radu Constantin and Giuvara, Dan E. and Filimon, Vlad and Alexiadi, Artemis M. and Narayanasamy, Sangara Narayanan and Ramasamy, Sadhasivam and Tarallo, Mariarita and Spinos, Theodoros and Kozadinos, Alexandros and Mylonakis, Emmanouil and Nanni, Lorenzo and Nair, Navya and Mutombo, Alex and Bhandoria, Geetu P. and Sahin Aker, Seda and Triunfo, Stefania and Rollo, Silvia and Peltrini, Roberto and Testa, Valentina and Bellini, Maria Irene and Palazon, Pedro and Lisi, Giorgio and Horesh, Nir and Yildirim, Ali Cihat and Coronas-Soucheiron, Maria and Guaitoli, Eleonora and Mastrovito, Sara and Dominguez, Rogelio Gregorio and Massaguer, Clara and Rega, Daniela and Calder{\'{o}}n Duque, Teresa and Marra, Ester and Milani, Marika Sharmayne and Salcedo Arroyo, Paula and Riba, Mireia and Martin-Sole, Oriol and Tamini, Nicolò and Litta, Francesco and Grimaldi, Sergio and Ramos Gon{\c{c}}alves, Flávia Letícia and Palini, Gian Marco and Benli, Sami and Zaccaria, Giulia and Vinci, Danilo and Osoria, Luis Gregorio and Carbonell Pradas, Mar and Negoi, Ionut and Nikaj, Herald and Nardi, Matteo and Bejarano Serrano, Miguel and Saliu, Fatmir and Dudi-Venkata, Nagendra N. and Chessa, Antonella and Capdevila, Blanca and Jamiri, Al Radjid and De Luca, Alessandro and Bavikatte, Akshay and Tarrado, Xavier and Romic, Ivan and Trelles, Nelson Fabricio and Nazir, Fozia and Julio, Abba and Avila Mercado, Octavio and Koh, Peng Soon and Irkorucu, Oktay and Tokocin, Merve and Sretenovic, Aleksandar and Mehraj, Asif and Cereda, Marco and Andr{\'{e}}, Ana S. and Ko{\"{e}}ter, Tijmen and Spampinato, Marcello G. and Tenconi, Silvia Maria and Magalh{\~{a}}es, Carlos Vieira and Bar{\~{a}}o, Inês Pintassilgo and Tilocca, Pier Luigi and Souza, Hamilton Petry and Gazia, Carlo and Izzo, Giuliano and Teixeira, Helga and Diaz-Elizondo, Jose Antonio and Montes-Manrique, Mario and Ortega Lechuga, Laura and Bhat, Rukaya and Bondurri, Andrea and Della Corte, Luigi and Martin, Marta P. and Domenech Plana, Anna and Tropeano, Francesca Paola and Armand Ugon, Gustavo J. and Odovic, Maja and Alhazmi, Ahmad H. and Galiandro, Federica and Mihailescu, Andrei and Di Saverio, Salomone and Merlini, Ilenia and Perandini, Alessio and Verze, Paolo and Wani, Ishfaq and De Haro Jorge, Irene and Rosso, Edoardo and Casanova, Joao and Lombardero, Ainhoa and Madhuri, Thumuluru Kavitha and Gil-Iba{\~{n}}ez, Blanca and Brockbank, Elly Clare and Alonso, Juan Manuel and Vadaparty, Annapurna and Habeeb, Tamer A.A.M. and Cuesta-Guardiola, Tatiana and Bannon, Aidan and Astapenka, Margaret and Cicerchia, Pierfranco Maria and Lapolla, Pierfrancesco and Meneghini, Simona and Sorokin, Pavel and Pedrini Cruz, Ricardo and Mingoli, Andrea and Sultan, Javed and Cokan, Andrej and Haidopoulos, Dimitrios and Giray, Burak and Napetti, Sara and Angeles, Martina Aida and Ibrahim, Ahmed Mohamed and Migliorelli, Federico and Gil-Moreno, Antonio and Bebia, Vicente and Acosta, Úrsula and Maniaci, Antonino and Cocuzza, Salvatore and Iannella, Giannicola and Cucinella, Giuseppe and Di Luca, Milena and Ronsivalle, Salvatore and Sakarellos, Panagiotis and Luglio, Gaetano and Hidig, Sakarie Mustafe and Parisi, Federica Maria and Adefemi, Ayodeji Kayode and Romano, Angela and Tadic, Boris and Palacios Huatuco, René M. and Raju, Lewin and Abufatima, Maraim Oshaik and Picciariello, Arcangelo and Mouaqit, Ouadii and Campanelli, Michela and Nardo, Bruno and Augustin, Goran and Wuheb, Ali and Pandanaboyana, Sanjay and Maneschi, Francesco and Caronna, Roberto and Rapacz, Kamil and Khan, Mansoor and Abu Serhan, Hashem and Rychlik, Agnieszka and Ducu, Ioana and Faur, Flaviu Ionut and Senanayake, Kithsiri Janakantha and Abbas, Ahmed and Mohamed, Arafa Sayed Ali and Mansour, Waleed Ahmad Ali Waleed and Khodry, Mostafa M. and Elsayed, Ahmed Hares and Shaban, Mahmoud and Elkhayat, Hussein and Sobh, Ahmed M.A. and Essa, Ahmad Sayed Reyad and Riad, Ebraam Faiez and Omar, Mohamed I. and Elammary, Mohammed Nagy and S{\'{a}}nchez-Guill{\'{e}}n, Luis and Nasr, Ahmed Mohamed Aly and Labib, Arsany M. and Shehata, Wafik Karam and Abdulwahab, Hossam Ramadan and Elsonbaty, Mostafa M. and Ahmed, Sileem and Rai, Sanjeet Kumar and Birlog, Clarisa and Seriau, Luca and Guglielmo, Stabile and Fouad, Mahmoud and Incollingo, Paola and Giraudo, Giorgio and Armellin, Claudia and Ronsini, Carlo and Caricato, Chiara and Clarizia, Guglielmo and Stecca, Tommaso and Perin, Luca and Anoldo, Pietro and Scabini, Stefano and Santandrea, Letizia and Zucchini, Valentina and Saullo, Paolina and Esposito, Sofia and Petrina, Adolfo and Tomasicchio, Giovanni and Pozzo, Mauro and Moretto, Gianluigi and Guzzetti, Sara and Lastraioli, Caterina and Franceschilli, Marzia and Matarazzo, Francesco and Grego, Andrea and Capuano, Marianna and Aprea, Giovanni and Guariniello, Anna and Scaravilli, Luca and Santarelli, Mauro and Altamura, Amedeo and Olivieri, Laura and Glavas, Dajana and Lauretta, Andrea and Fusario, Daniele and Cricr{\`{i}}, Michele and Maggi, Federico and Giacometti, Marco and Baiocchi, Gian Luca and Sbacco, Valentina and Calo', Pietro Giorgio and Turco, Nicolò and Bettini, Chiara and Tufo, Andrea and Barberis, Andrea and Mastronardi, Manuela and Emma, Emilio Paolo and Marinello, Peter and Zuliani, Antonia Lavinia and Montani, Davide and Milito, Pamela and Lovisetto, Federico and Morezzi, Daniele and Laracca, Giovanni Guglielmo and Rho, Maurizio and Lauteri, Giulia and Cuka, Dhimiter and Colli, Francesco and Antonelli, Amedeo and La Vaccara, Vincenzo and Bellocchia, Alex B. and Gargarella, Simone and Tartaglia, Ernesto and Barbieri, Stefano and Pacilli, Mario and Roveroni, Maurizio and Chiappetta, Maria Francesca and Anania, Marco and Vannelli, Alberto and Fortuna, Laura and Bottari, Andrea and Poto, Gianmario Edoardo and Mondi, Isabella and Mascian{\`{a}}, Gianluca and Bonafede, Martina and Marano, Alessandra and Resca, Luca and Bonomo, Luca Domenico and Galasso, Elisa and Salimian, Nick and Anedda, Giacomo and Soave, Alessandro and Torre, Beatrice and Corsale, Italo and Beggiato, Marco and Lombardo, Ezio and Pisicchio, Simona and Osso, Mariasara and Puddu, Silvia and Bocchino, Antonio and Paglione, Daniele and Lantone, Giuliano and Manara, Michele and Prota, Giovanni and Baronio, Gianluca and Quarti, Luca Mattia and Esposito, Francesco and Manigrasso, Michele and Morelli, Michele and Rhomberg, Thomas and Marzano, Mauro and Abd El-Ghani, Wael M.A. and Losco, Luigi and Caputo, Glenda and Stampaljia, Tamara and Lucidi, Alessandro and Petrillo, Marco},
    pages = {110049},
    volume = {195},
    doi = {10.1016/j.surg.2025.110049},
    issn = {15327361}
}

@article{vantHullenaar2017ErgonomicSurgery,
    title = {{Ergonomic assessment of the da Vinci console in robot-assisted surgery}},
    year = {2017},
    journal = {Innovative Surgical Sciences},
    author = {van 't Hullenaar, Cas D.P. and Hermans, Ben and Broeders, Ivo A.M.J.},
    number = {2},
    pages = {97--104},
    volume = {2},
    doi = {10.1515/iss-2017-0007},
    issn = {23647485}
}

@article{Wong2025ErgonomicReview,
    title = {{Ergonomic challenges and barriers of robotic surgery—a review}},
    year = {2025},
    journal = {Annals of Laparoscopic and Endoscopic Surgery},
    author = {Wong, Shing Wai and Wong, Audrey Lee},
    number = {},
    pages = {28},
    volume = {10},
    doi = {10.21037/ales-25-10},
    issn = {25186973}
}

@article{Hokenstad2021ErgonomicStudy,
    title = {{Ergonomic robotic console configuration in gynecologic surgery: An interventional study}},
    year = {2021},
    journal = {Journal of Minimally Invasive Gynecology},
    author = {Hokenstad, Erik D. and Hallbeck, M. Susan and Lowndes, Bethany R. and Morrow, Melissa M. and Weaver, Amy L. and McGree, Michaela and Glaser, Gretchen E. and Occhino, John A.},
    number = {4},
    pages = {850--859},
    volume = {28},
    doi = {10.1016/j.jmig.2020.07.017},
    issn = {15534669}
}

@article{Kenney2009FaceSurgery,
    title = {{Face, content, and construct validity of dV-Trainer, a novel virtual reality simulator for robotic surgery}},
    year = {2009},
    journal = {Urology},
    author = {Kenney, Patrick A. and Wszolek, Matthew F. and Gould, Justin J. and Libertino, John A. and Moinzadeh, Alireza},
    number = {6},
    pages = {1288--1292},
    volume = {73},
    doi = {10.1016/j.urology.2008.12.044},
    issn = {00904295}
}

@article{Furuya2013FlexibilityPerformance,
    title = {{Flexibility of movement organization in piano performance}},
    year = {2013},
    journal = {Frontiers in Human Neuroscience},
    author = {Furuya, Shinichi and Altenm{\"{u}}ller, Eckart},
    number = {},
    pages = {173},
    volume = {7},
    doi = {10.3389/fnhum.2013.00173},
    issn = {16625161}
}

@article{Guimaraes2020FreezingReview,
    title = {{Freezing degrees of freedom during motor learning: A systematic review}},
    year = {2020},
    journal = {Motor Control},
    author = {Guimar{\~{a}}es, Anderson Nascimento and Ugrinowitsch, Herbert and Dascal, Juliana Bayeux and Porto, Alessandra Beggiato and Okazaki, Victor Hugo Alves},
    number = {3},
    pages = {457--471},
    volume = {24},
    doi = {10.1123/MC.2019-0060},
    issn = {15432696}
}

@article{Smith2014FundamentalsDevelopment,
    title = {{Fundamentals of robotic surgery: A course of basic robotic surgery skills based upon a 14-society consensus template of outcomes measures and curriculum development}},
    year = {2014},
    journal = {International Journal of Medical Robotics and Computer Assisted Surgery},
    author = {Smith, Roger and Patel, Vipul and Satava, Richard},
    number = {3},
    pages = {379--384},
    volume = {10},
    doi = {10.1002/rcs.1559},
    issn = {1478596X}
}

@article{Oquendo2024HapticEnvironment,
    title = {{Haptic guidance and haptic error amplification in a virtual surgical robotic training environment}},
    year = {2024},
    journal = {IEEE Transactions on Haptics},
    author = {Oquendo, Yousi A and Coad, Margaret M and Wren, Sherry M and Lendvay, Thomas S and Nisky, Ilana and Jarc, Anthony M and Okamura, Allison M and Chua, Zonghe},
    number = {3},
    pages = {417--428},
    volume = {17},
    doi = {doi.org/10.1109/TOH.2024.335012}
}

@article{Gonzalez1997HowMoments,
    title = {{How muscle architecture and moment arms affect wrist flexion-extension moments}},
    year = {1997},
    journal = {Journal of Biomechanics},
    author = {Gonzalez, Roger V. and Buchanan, Thomas S. and Delp, Scott L.},
    number = {7},
    pages = {705--712},
    volume = {30},
    doi = {10.1016/S0021-9290(97)00015-8},
    issn = {00219290}
}

@article{Milstein2018Human-centeredSystem,
    title = {{Human-centered transparency of grasping via a robot-assisted minimally invasive surgery system}},
    year = {2018},
    journal = {IEEE Transactions on Human-Machine Systems},
    author = {Milstein, Amit and Ganel, Tzvi and Berman, Sigal and Nisky, Ilana},
    number = {4},
    pages = {349--358},
    volume = {48},
    doi = {10.1109/THMS.2018.2846033},
    issn = {21682291}
}

@article{Yu2017IntraoperativeQuestionnaires,
    title = {{Intraoperative workload in robotic surgery assessed by wearable motion tracking sensors and questionnaires}},
    year = {2017},
    journal = {Surgical Endoscopy},
    author = {Yu, Denny and Dural, Cem and Morrow, Melissa M.B. and Yang, Liyun and Collins, Justin W. and Hallbeck, Susan and Kjellman, Magnus and Forsman, Mikael},
    number = {2},
    pages = {877--886},
    volume = {31},
    doi = {10.1007/s00464-016-5047-y},
    issn = {14322218}
}

@article{Wu2005ISBHand,
    title = {{ISB recommendation on definitions of joint coordinate systems of various joints for the reporting of human joint motion - Part II: Shoulder, elbow, wrist and hand}},
    year = {2005},
    journal = {Journal of Biomechanics},
    author = {Wu, Ge and van der Helm, Frans C.T. and Veeger, H. E.J. and Makhsous, Mohsen and Van Roy, Peter and Anglin, Carolyn and Nagels, Jochem and Karduna, Andrew R. and McQuade, Kevin and Wang, Xuguang and Werner, Frederick W. and Buchholz, Bryan},
    number = {5},
    pages = {981--992},
    volume = {38},
    doi = {10.1016/j.jbiomech.2004.05.042},
    issn = {00219290}
}

@article{Nisky2013KinematicStudy,
    title = {{Kinematic analysis of motor performance in robot-assisted surgery: A preliminary study}},
    year = {2013},
    journal = {Studies in Health Technology and Informatics},
    author = {Nisky, Ilana and Patil, Sangram and Hsieh, Michael H. and Okamura, Allison M.},
    pages = {302--308},
    volume = {184},
    doi = {10.3233/978-1-61499-209-7-302},
    issn = {18798365}
}

@article{Wagner2012MovementTechniques,
    title = {{Movement variability and skill level of various throwing techniques}},
    year = {2012},
    journal = {Human Movement Science},
    author = {Wagner, Herbert and Pfusterschmied, Jürgen and Klous, Miriam and von Duvillard, Serge P. and M{\"{u}}ller, Erich},
    number = {1},
    pages = {78--90},
    volume = {31},
    doi = {10.1016/j.humov.2011.05.005},
    issn = {01679457}
}

@article{Caccianiga2021Multi-sensoryVisuo-haptic,
    title = {{Multi-sensory guidance and feedback for simulation-based training in robot assisted surgery: A preliminary comparison of visual, haptic, and visuo-haptic}},
    year = {2021},
    journal = {IEEE Robotics and Automation Letters},
    author = {Caccianiga, Guido and Mariani, Andrea and Galli de Paratesi, Chiara Galli and Menciassi, Arianna and De Momi, Elena},
    number = {2},
    pages = {3801--3808},
    volume = {6},
    doi = {10.1109/LRA.2021.3063967},
    issn = {23773766}
}

@article{Uhlrich2022MuscleForce,
    title = {{Muscle coordination retraining inspired by musculoskeletal simulations reduces knee contact force}},
    year = {2022},
    journal = {Scientific Reports},
    author = {Uhlrich, Scott D. and Jackson, Rachel W. and Seth, Ajay and Kolesar, Julie A. and Delp, Scott L.},
    number = {1},
    pages = {9842},
    volume = {12},
    doi = {10.1038/s41598-022-13386-9},
    issn = {20452322}
}

@article{Giberti2014MusculoskeletalAnalysis,
    title = {{Musculoskeletal disorders among robotic surgeons: A questionnaire analysis}},
    year = {2014},
    journal = {Archivio Italiano di Urologia e Andrologia},
    author = {Giberti, Claudio and Gallo, Fabrizio and Francini, Luca and Signori, Alessio and Testa, Marco},
    number = {2},
    pages = {95--98},
    volume = {86},
    doi = {10.4081/aiua.2014.2.95},
    issn = {22824197}
}

@article{Balasubramanian2015OnSmoothness,
    title = {{On the analysis of movement smoothness}},
    year = {2015},
    journal = {Journal of NeuroEngineering and Rehabilitation},
    author = {Balasubramanian, Sivakumar and Melendez-Calderon, Alejandro and Roby-Brami, Agnes and Burdet, Etienne},
    number = {12},
    pages = {112},
    volume = {2},
    doi = {10.1186/s12984-015-0090-9},
    issn = {17430003}
}

@article{Uhlrich2023OpenCap:Videos,
    title = {{OpenCap: Human movement dynamics from smartphone videos}},
    year = {2023},
    journal = {PLoS Computational Biology},
    author = {Uhlrich, Scott D. and Falisse, Antoine and Kidzi{\'{n}}ski, {\L}ukasz and Muccini, Julie and Ko, Michael and Chaudhari, Akshay S. and Hicks, Jennifer L. and Delp, Scott L.},
    number = {10},
    pages = {e1011462},
    volume = {19},
    doi = {10.1371/journal.pcbi.1011462},
    issn = {15537358}
}

@article{AlBorno2022OpenSense:Durations,
    title = {{OpenSense: An open-source toolbox for inertial-measurement-unit-based measurement of lower extremity kinematics over long durations}},
    year = {2022},
    journal = {Journal of NeuroEngineering and Rehabilitation},
    author = {Al Borno, Mazen and O’Day, Johanna and Ibarra, Vanessa and Dunne, James and Seth, Ajay and Habib, Ayman and Ong, Carmichael and Hicks, Jennifer and Uhlrich, Scott and Delp, Scott},
    number = {1},
    pages = {22},
    volume = {19},
    doi = {10.1186/s12984-022-01001-x},
    issn = {17430003}
}

@article{Delp2007OpenSim:Movement,
    title = {{OpenSim: Open-source software to create and analyze dynamic simulations of movement}},
    year = {2007},
    journal = {IEEE Transactions on Biomedical Engineering},
    author = {Delp, Scott L. and Anderson, Frank C. and Arnold, Allison S. and Loan, Peter and Habib, Ayman and John, Chand T. and Guendelman, Eran and Thelen, Darryl G.},
    number = {11},
    pages = {1940--1950},
    volume = {54},
    doi = {10.1109/TBME.2007.901024},
    issn = {00189294}
}

@article{Gerull2020OperativeCurriculum,
    title = {{Operative performance outcomes of a simulator-based robotic surgical skills curriculum}},
    year = {2020},
    journal = {Surgical Endoscopy},
    author = {Gerull, William and Zihni, Ahmed and Awad, Michael},
    number = {10},
    pages = {4543--4548},
    volume = {34},
    doi = {10.1007/s00464-019-07243-6},
    issn = {14322218}
}

@article{Satava2020ProvingCurriculumb,
    title = {{Proving the effectiveness of the fundamentals of robotic surgery (FRS) skills curriculum}},
    year = {2020},
    journal = {Annals of Surgery},
    author = {Satava, Richard M. and Stefanidis, Dimitrios and Levy, Jeffrey S. and Smith, Roger and Martin, John R. and Monfared, Sara and Timsina, Lava R. and Darzi, Ara Wardkes and Moglia, Andrea and Brand, Timothy C. and Dorin, Ryan P. and Dumon, Kristoffel R. and Francone, Todd D. and Georgiou, Evangelos and Goh, Alvin C. and Marcet, Jorge E. and Martino, Martin A. and Sudan, Ranjan and Vale, Justin and Gallagher, Anthony G.},
    number = {2},
    pages = {384--392},
    volume = {272},
    doi = {10.1097/SLA.0000000000003220},
    issn = {15281140}
}

@article{Knudson2007QualitativeCoaching,
    title = {{Qualitative biomechanical principles for application in coaching}},
    year = {2007},
    journal = {Sports Biomechanics},
    author = {Knudson, Duane},
    number = {1},
    pages = {109--118},
    volume = {6},
    doi = {10.1080/14763140601062567},
    issn = {14763141}
}

@article{Seeliger2024SkillPlatforms,
    title = {{Skill progress during a dedicated societal robotic surgery training curriculum including several robotic surgery platforms}},
    year = {2024},
    journal = {Surgical Endoscopy},
    author = {Seeliger, Barbara and Pavone, Matteo and Schr{\"{o}}der, Wolfgang and Kr{\"{u}}ger, Colin M. and Bruns, Christiane J. and Scambia, Giovanni and Mutter, Didier and Marescaux, Jacques and Fuchs, Hans F.},
    number = {9},
    pages = {5405--5412},
    volume = {38},
    doi = {10.1007/s00464-024-11128-8},
    issn = {14322218}
}

@article{Plerhoples2012TheSurgery,
    title = {{The aching surgeon: A survey of physical discomfort and symptoms following open, laparoscopic, and robotic surgery}},
    year = {2012},
    journal = {Journal of Robotic Surgery},
    author = {Plerhoples, Timothy A. and Hernandez-Boussard, Tina and Wren, Sherry M.},
    number = {1},
    pages = {65--72},
    volume = {6},
    doi = {10.1007/s11701-011-0330-3},
    issn = {18632483}
}

@book{Bernstein1967TheMovements,
    title = {{The Co-ordination and Regulation of Movements}},
    year = {1967},
    author = {Bernstein, Nikolai A.},
    publisher = {Pergamon Press}
}

@article{Jeannerod1984TheMovements,
    title = {{The timing of natural prehension movements}},
    year = {1984},
    journal = {Journal of Motor Behavior},
    author = {Jeannerod, M.},
    number = {3},
    pages = {235--254},
    volume = {16},
    doi = {10.1080/00222895.1984.10735319},
    issn = {19401027}
}

@inproceedings{Coad2017TrainingSystem,
    title = {{Training in divergent and convergent force fields during 6-DOF teleoperation with a robot-assisted surgical system}},
    year = {2017},
    booktitle = {IEEE World Haptics Conference},
    author = {Coad, Margaret M. and Okamura, Allison M. and Wren, Sherry and Mintz, Yoav and Lendvay, Thomas S. and Jarc, Anthony M. and Nisky, Ilana},
    pages = {195--200},
    address = {Munich, Germany},
    doi = {10.1109/WHC.2017.7989900}
}

@article{Sheetz2020TrendsProcedures,
    title = {{Trends in the adoption of robotic surgery for common surgical procedures}},
    year = {2020},
    journal = {JAMA Network Open},
    author = {Sheetz, Kyle H. and Claflin, Jake and Dimick, Justin B.},
    number = {1},
    pages = {e1918911},
    volume = {3},
    doi = {10.1001/jamanetworkopen.2019.18911},
    issn = {25743805}
}

@article{Bonner2023TrendsBeneficiaries,
    title = {{Trends in use of robotic surgery for privately insured patients and Medicare fee-for-service beneficiaries}},
    year = {2023},
    journal = {JAMA Network Open},
    author = {Bonner, Sidra N. and Thumma, Jyothi R. and Dimick, Justin B. and Sheetz, Kyle H.},
    number = {5},
    pages = {e2315052},
    volume = {6},
    doi = {10.1001/jamanetworkopen.2023.15052},
    issn = {25743805}
}

@article{Nisky2014UncontrolledNovices,
    title = {{Uncontrolled manifold analysis of arm joint angle variability during robotic teleoperation and freehand movement of surgeons and novices}},
    year = {2014},
    journal = {IEEE Transactions on Biomedical Engineering},
    author = {Nisky, Ilana and Hsieh, Michael H. and Okamura, Allison M.},
    number = {12},
    pages = {2869--2881},
    volume = {61},
    doi = {10.1109/TBME.2014.2332359},
    issn = {15582531}
}

@article{Afgin2017VisuomotorDelays,
    title = {{Visuomotor resolution in telerobotic grasping with transmission delays}},
    year = {2017},
    journal = {Frontiers in Robotics and AI},
    author = {Afgin, Omri and Sagi, Nir and Nisky, Ilana and Ganel, Tzvi and Berman, Sigal},
    number = {},
    pages = {54},
    volume = {4},
    doi = {10.3389/frobt.2017.00054},
    issn = {22969144}
}

@article{Lai2017WhyTasks,
    title = {{Why are antagonist muscles co-activated in my simulation? A musculoskeletal model for analysing human locomotor tasks}},
    year = {2017},
    journal = {Annals of Biomedical Engineering},
    author = {Lai, Adrian K.M. and Arnold, Allison S. and Wakeling, James M.},
    number = {12},
    pages = {2762--2774},
    volume = {45},
    doi = {10.1007/s10439-017-1920-7},
    issn = {15739686}
}

\end{document}